\ifdefined\TITfinal
  \documentclass[10pt,journal,twocolumn,letterpaper]{IEEEtran}
\else
  \documentclass[12pt,journal,onecolumn,letterpaper]{IEEEtran}
\fi
\usepackage[T1]{fontenc}
\usepackage{amsmath,amssymb,amsthm}
\usepackage{array,booktabs,enumitem}
\usepackage{cite}
\usepackage[hidelinks]{hyperref}
\hypersetup{pdfauthor={Huiyue Lei, Haojie Gu, Jun Zhang},
  pdftitle={List Decoding of Hyperderivative Reed-Solomon Codes up to the Singleton Bound},
  pdfkeywords={Hasse derivatives, hyperderivative Reed-Solomon codes, list decoding, ordered metrics}}
\newtheorem{theorem}{Theorem}[section]

\newtheorem{lemma}[theorem]{Lemma}
\newtheorem{proposition}[theorem]{Proposition}
\newtheorem{corollary}[theorem]{Corollary}
\theoremstyle{definition}
\newtheorem{definition}[theorem]{Definition}
\newtheorem{example}[theorem]{Example}
\newtheorem{remark}[theorem]{Remark}
\newcommand{\F}{\mathbb F}
\newcommand{\Z}{\mathbb Z}
\newcommand{\HRS}{\operatorname{HRS}}
\newcommand{\RS}{\operatorname{RS}}
\newcommand{\Mat}{\operatorname{Mat}}
\newcommand{\pts}{\mathbf{A}}
\newcommand{\recv}{\mathbf{y}}
\newcommand{\EV}{\operatorname{EV}_{\pts}}
\newcommand{\dn}{d_N}
\newcommand{\wt}{\omega_N}
\newcommand{\hder}[1]{\partial^{(#1)}}
\newcommand{\wdeg}{\operatorname{wdeg}}
\newcommand{\agr}{\operatorname{agr}_N}
\newcommand{\NN}{\Z_{\ge0}}
\newcounter{algorithm}
\newenvironment{algobox}[1]{%
  \par\medskip\noindent\begin{minipage}{\linewidth}
  \refstepcounter{algorithm}\hrule\smallskip
  \textbf{Algorithm \thealgorithm. #1}\par\smallskip
}{\smallskip\hrule\end{minipage}\par\medskip}
\setlist[enumerate]{leftmargin=*,itemsep=3pt,topsep=4pt}
\allowdisplaybreaks[1]
\ifCLASSOPTIONtwocolumn
  \newcommand{\narrowbreak}{\\}
\else
  \newcommand{\narrowbreak}{}
\fi
\begin{document}
\title{List Decoding of Hyperderivative Reed--Solomon Codes up to the Singleton Bound}
\author{Huiyue~Lei, Haojie~Gu, and Jun~Zhang%
\thanks{This work was presented in part at the 2026 IEEE International Symposium on Information Theory, Guangzhou, China.}%
\thanks{The authors are with the School of Mathematical Sciences, Capital Normal University, Beijing, China (e-mail: 362885063@qq.com, 2200502051@cnu.edu.cn, junz@cnu.edu.cn).}%
}
\maketitle

\begin{abstract}
A hyperderivative Reed--Solomon code records the first $s$ Taylor coefficients of a polynomial of degree less than $t$ at each of $r$ distinct points over a field of size $q$ and characteristic $p$. In the Niederreiter--Rosenbloom--Tsfasman metric, each column contributes its correct prefix length to the agreement. We give a deterministic algorithm for list decoding these codes up to the Singleton bound in this metric. Write $n=rs$ for the code length and $R=t/n$ for the rate. Fix a positive integer $\kappa$ and a rational $0<\varepsilon<1$. If $t\le\kappa p$ and $R\le1-\varepsilon$, the algorithm returns exactly the messages within distance $\lfloor(1-R-\varepsilon)n\rfloor$ of the received word. The running time is polynomial in $n$ and $\log q$, uniformly in $s$ and $R$, even when the rate tends to zero. For fixed $s$, the bit complexity is $n^{\kappa\exp(O(\log(2s)/\varepsilon))}\operatorname{poly}(\log q)$. Let $\ell=\lceil4/\varepsilon\rceil$ and $S=\lceil4\ell/\varepsilon\rceil$. For $s\ge S$, the bit complexity improves to $n^{O(\kappa/\varepsilon)}\operatorname{poly}(\log q)$. In this range of multiplicities, we bound the list size by $O_\kappa(\varepsilon^{-(\kappa+1)})$ at all rates and by $O_{\kappa,R_0}(\varepsilon^{-2})$ for $R\ge R_0>0$. If $s\ge S$ and $p\ge t$, the list contains at most $\ell$ messages. For $s\ge S$ and $t=(\kappa-1)p+b$ with $\kappa\ge2$ and fixed $1\le b\le p$, the list size is $O_{\kappa,b}(\varepsilon^{-\kappa})$. We construct decoding balls containing $\Theta_\kappa(\varepsilon^{-\kappa})$ messages at rates tending to zero, showing that the exponent $\kappa$ is sharp.
\end{abstract}

\begin{IEEEkeywords}
Hasse derivatives, hyperderivative Reed--Solomon codes, list decoding, Singleton bound.
\end{IEEEkeywords}

\section{Introduction}\label{sec:intro}
Even if every column of a received matrix contains an error, the entries before the first error in each column may together determine the transmitted polynomial. The decoder does not know where these prefixes end. How much agreement in these prefixes suffices for efficient list decoding?

Let $\F_q$ be a finite field of size $q$ and characteristic $p$. A hyperderivative Reed--Solomon (HRS) code evaluates a polynomial of degree less than $t$ and its Hasse derivatives of orders $1,\ldots,s-1$ at $r$ distinct points. The resulting $s\times r$ matrix has scalar length $n=rs$ and rate $R=t/n$. In the Niederreiter--Rosenbloom--Tsfasman (NRT) metric, a column whose longest correct prefix has length $h$ contributes $h$ to the agreement and $s-h$ to the distance. The minimum distance is $n-t+1$, meeting the Singleton bound \cite{rt,skriganov}.

The algebraic structure of HRS codes has also been studied through duality and Schur products. Li et al.~\cite{lzfzh} described the Euclidean dual by reversing the derivative order and applying an invertible triangular transformation in each column. Gu, Zhu and Zhang \cite{gzz} bounded the dimension of the Schur square, the span of all entrywise products of two codewords, and determined it exactly for a range of parameters. Of particular relevance to decoding, Zhu et al.~\cite[Theorems~3.1--3.3]{zgzl} proved that the NRT covering radius is $n-t$ and characterized the words at this distance by MDS extensions and polynomial remainders.

We consider the list decoding problem of HRS codes in this paper. Our main result, Theorem~\ref{thm:bounded-ratio}, gives a deterministic list decoder up to relative radius $1-R-\varepsilon$ whenever $1\le t\le\kappa p$ and $R\le1-\varepsilon$. For fixed $0<\varepsilon<1$ and a fixed positive integer $\kappa$, the bit complexity is polynomial in $n$ and $\log q$, uniformly in $s$ and $R$. In particular, the rate may tend to zero and the dimension may exceed the characteristic.

For fixed $s$, the main step is to construct a differential equation satisfied by every message in the decoding ball. The highest derivative order $d$ allowed in the equation controls the number of parameters needed to reconstruct a message. A finite interpolation criterion allows us to choose $d$ independently of the rate, with $\log d=O(\log(2s)/\varepsilon)$. The resulting exponent of $n$ in the bit complexity is at most $\kappa\exp(O_s(1/\varepsilon))$.

For large multiplicities the list size depends markedly on the characteristic. Let $\ell=\lceil4/\varepsilon\rceil$ and suppose $s\ge\lceil4\ell/\varepsilon\rceil$. If $t\le p$, our average-radius bound gives at most $\ell$ messages. Already at $t=p+1$, a ball can contain $\Theta(\varepsilon^{-2})$ messages. More generally, for $t\le\kappa p$ the list size is $O_\kappa(\varepsilon^{-(\kappa+1)})$ at all rates and $O_{\kappa,R_0}(\varepsilon^{-2})$ for $R\ge R_0>0$. When $t=(\kappa-1)p+b$ with $\kappa\ge2$ and fixed $1\le b\le p$, the upper bound improves to $O_{\kappa,b}(\varepsilon^{-\kappa})$. This exponent is sharp. For each sufficiently small $\varepsilon$, we construct a ball containing exactly $\binom r\kappa$ messages, where $r=\lfloor1/(2\varepsilon)\rfloor$. The rate tends to zero with $\varepsilon$.

\subsection{Decoding radius and list size}
The NRT metric arose in the study of uniform distribution \cite{niederreiter,rt}. Skriganov \cite{skriganov} characterized optimum finite point distributions in terms of NRT-MDS codes and constructed such distributions by Hermite interpolation. A related application occurs in communication over slow-fading channels. In an NRT-MDS code of dimension $t$, any collection of column prefixes of total length $t$ determines the codeword. This is the recovery property of universally decodable matrices. Ganesan and Vontobel \cite{gvudm} constructed such matrices using Hasse derivatives.

For known suffix erasures it therefore suffices to collect $t$ surviving initial entries. For errors at unknown locations we ask for every message whose correct prefixes have total length at least $t+\varepsilon n$. Throughout the paper, decoding up to the Singleton bound means attaining this guarantee for each fixed $\varepsilon>0$. Proposition~\ref{prop:singleton} explains why $1-R$ is the limiting relative radius for polynomial list size.

Write $\F_q[X]_{<t}$ for the polynomials of degree less than $t$, including zero. For a vector $\pts=(\alpha_1,\ldots,\alpha_r)$ of distinct evaluation points, let $\EV(f)$ be the HRS evaluation matrix and $\dn$ the NRT distance. We take all fixed accuracy parameters and auxiliary rate bounds to be rational so that thresholds can be computed exactly. Each field element has a unique $\Theta(\log q)$-bit encoding, with arithmetic and equality tests costing $\operatorname{poly}(\log q)$ bit operations. The received matrix occupies $\Theta(n\log q)$ bits.

We first state the decoding guarantees under the assumption $p\ge t$.

\begin{theorem}\label{thm:fixed-intro}
Fix an integer $s\ge1$ and $0<\varepsilon<1$. Let $n=rs$, $1\le t\le(1-\varepsilon)n$ and $p=\operatorname{char}\F_q\ge t$. Given $\pts$, $t$ and $\recv\in\Mat_{s\times r}(\F_q)$, a deterministic algorithm returns exactly
\[
 \bigl\{f\in\F_q[X]_{<t}:
       \dn(\recv,\EV(f))\le\lfloor n-t-\varepsilon n\rfloor\bigr\}.
\]
The bit complexity and list size are bounded, respectively, by
\[
 n^{\exp(O(\log(2s)/\varepsilon))}\operatorname{poly}(\log q)
 \quad\text{and}\quad n^{\exp(O(\log(2s)/\varepsilon))}.
\]
\end{theorem}

The exponent in Theorem~\ref{thm:fixed-intro} depends on $s$. For large $s$, the received columns supply enough derivatives to use a linear equation whose order depends only on $\varepsilon$.

\begin{theorem}\label{thm:uniform-intro}
Fix $0<\varepsilon<1$. Under the hypotheses of Theorem~\ref{thm:fixed-intro}, with $s\ge1$ now part of the input, a single deterministic algorithm returns the same list in $n^{\exp(O(\log(2/\varepsilon)/\varepsilon))}\operatorname{poly}(\log q)$ bit operations. The list size is at most $n^{\exp(O(\log(2/\varepsilon)/\varepsilon))}$. Put $\ell=\lceil4/\varepsilon\rceil$. If $s\ge\lceil4\ell/\varepsilon\rceil$, the time is $n^{O(1/\varepsilon)}\operatorname{poly}(\log q)$ and the list size is at most $\ell$.
\end{theorem}

Theorem~\ref{thm:bounded-ratio} gives the same radius for $t\le\kappa p$. For arbitrary $s$, it suffices to multiply the exponents of $n$ in the general time and list size bounds of Theorem~\ref{thm:uniform-intro} by $\kappa$. For $s\ge\lceil4\ell/\varepsilon\rceil$, the running time is $n^{O(\kappa/\varepsilon)}\operatorname{poly}(\log q)$, and Table~\ref{tab:list} summarizes the list size bounds. In this range of multiplicities, sufficiently many evaluation points restore the bound $\ell$ even when $t>p$. If the characteristic is unrestricted, Proposition~\ref{prop:unbounded} gives superpolynomial lists at a fixed gap to $1-R$ for every fixed $s$.

\begin{table*}[!t]
\caption{Output list size at radius $\lfloor n-t-\varepsilon n\rfloor$ for $R\le1-\varepsilon$, $t\le\kappa p$,
$\ell=\lceil4/\varepsilon\rceil$ and $s\ge\lceil4\ell/\varepsilon\rceil$}
\label{tab:list}
\centering
\renewcommand{\arraystretch}{1.24}
\begin{tabular*}{\textwidth}{@{\extracolsep{\fill}}lll@{}}
\toprule
Additional hypothesis & Upper bound & Source\\
\midrule
None & $O_\kappa(\varepsilon^{-(\kappa+1)})$ & Theorem~\ref{thm:bounded-ratio}\\
$R\ge R_0>0$ & $O_{\kappa,R_0}(\varepsilon^{-2})$ & Theorem~\ref{thm:bounded-ratio}\\
$t=(\kappa-1)p+b$, fixed $1\le b\le p$ & $O_{\kappa,b}(\varepsilon^{-\kappa})$ & \eqref{eq:short-layer}, Remark~\ref{rem:ratio-lower}\\
$p\ge t$ & $\ell$ & Corollary~\ref{cor:large-s-bit}\\
$p\ge s\ell$ or $r\ge2(\kappa-1)\ell/\varepsilon$ & $\ell$ & Proposition~\ref{prop:ratio-average}\\
\bottomrule
\end{tabular*}
\end{table*}

\subsection{Earlier decoding bounds}
Two Johnson-type bounds provide benchmarks for the NRT metric. Barg and Purkayastha \cite{bp07,bp09} bounded the size of a constant-weight ordered code. Their argument also bounds the number of codewords in an NRT ball. Gu, Lei and Zhang \cite[Theorem~III.2]{glz} obtained a Johnson bound by comparing NRT and Hamming distances. The two radii agree for $s=1$. For $s>1$ the prefix count in \cite{bp07} gives a larger radius whenever both bounds apply, as shown in Section~\ref{subsec:Johnson}.

Gu and Zhang \cite{gz} developed a Welch--Berlekamp algorithm for unique decoding of HRS codes. Our conference paper \cite{glz} used a linear interpolation equation for list decoding. For $0<R<1$ and $(s-\ell+1)r\ge t$, the relative radius given by that interpolation step, up to integer rounding, is
\begin{equation}\label{eq:old-radius}
 \rho_\ell=\frac{\ell}{\ell+1}
 \left(\frac{s-\ell+1}{s}-R\right),\qquad 1\le\ell\le s .
\end{equation}
Whether $\rho_\ell$ exceeds either Johnson radius depends on the parameters (Section~\ref{subsec:compare}). The gap to $1-R$ is
\begin{equation}\label{eq:old-gap}
 (1-R)-\rho_\ell
 =\frac{1-R}{\ell+1}+\frac{\ell(\ell-1)}{s(\ell+1)}>0 .
\end{equation}
For fixed $s$ and $0<R<1$, even the best choice of $\ell$ leaves a positive gap. For growing $s$, one may let $\ell$ tend to infinity with $\ell/s\to0$.

For fixed $s$ and bounded $t/p$, we close this gap by allowing derivatives of order $s$ and higher in the interpolation equation. For large $s$, we retain the interpolation radius of \cite[Eq.~(7)]{glz}. Under $p\ge t$ we prove the kernel bound without assuming $s\le p$, recover nearby messages without enumerating the affine solution space, and bound the final list size by $\ell$.

For ordinary Reed--Solomon codes, Naskr\k{e}cki \cite{nas} introduced the first derivative as an interpolation variable even though its values are not transmitted. Brakensiek, Chen, Putterman, Zhang and Zheng (BCPZZ) \cite{bcpzz} used higher hidden derivatives to reach capacity. Harsha, Kumar and Saptharishi (HKS) \cite{hks} gave a weighted simplex of interpolation monomials. Table~\ref{tab:prior} distinguishes the field assumptions and complexity bounds of these and subsequent algorithms. We give the precise specialization to $s=1$ in Section~\ref{subsec:rs}.

Univariate multiplicity codes use the same evaluations with the block Hamming distance $d_{\rm block}$, which counts columns containing an error. The algorithms of Kopparty \cite{kop} and Guruswami and Wang \cite{gw} attain radii approaching $1-R$ as the multiplicity grows. Kopparty, Ron-Zewi, Saraf and Wootters \cite{krsw} also treated high message degrees over a prime field. For $p>t$, Goyal, Harsha, Kumar and Shankar \cite[Theorem~1]{ghks} gave a randomized algorithm for block list recovery. For fixed input list size, fixed gap and sufficiently large fixed multiplicity, its cost in field operations is nearly linear in $r$. Since $\dn\le s\,d_{\rm block}$, we may also decode up to $\lfloor(1-R-\varepsilon)r\rfloor$ block errors by running our NRT decoder and testing the block distance of each output. The reverse inclusion of balls can fail. An error in the last entry of every column gives relative block distance $1$ and relative NRT distance $1/s$.

\begin{table*}[!t]
\caption{Selected list-decoding guarantees. For $s=1$, $r$ is the code length. The gap $\varepsilon$ is fixed.}
\label{tab:prior}
\centering
\renewcommand{\arraystretch}{1.22}
\setlength{\tabcolsep}{4pt}
\begin{tabular*}{\textwidth}{@{\extracolsep{\fill}}>{\raggedright\arraybackslash}p{0.25\textwidth}>{\raggedright\arraybackslash}p{0.19\textwidth}>{\raggedright\arraybackslash}p{0.48\textwidth}@{}}
\toprule
Work & Metric & Guarantee and main conditions\\
\midrule
Kopparty \cite{kop}, Guruswami--Wang \cite{gw} & Block Hamming & Radius approaching $1-R$ with increasing multiplicity under their field hypotheses.\\
Gu--Lei--Zhang \cite{glz} & NRT & Radius \eqref{eq:old-radius} leaves a positive gap for fixed $s$ and $R$.\\
BCPZZ \cite{bcpzz} & Hamming, $s=1$ & All rates over prime fields $q\ge C_\varepsilon r$. Time and list bound polynomial in $q$.\\
HKS \cite{hks} & Hamming, $s=1$ & $p>t$ and rate bounded away from zero. Hidden-derivative interpolation at capacity.\\
Jeronimo \cite{jer} & Hamming, $s=1$ & All rates over prime fields $q\ge r$. List size polynomial in $r$, time polynomial in $q$.\\
Dao--Kominers--Thaler \cite{dkt} & Hamming, $s=1$ & All rates for $p\ge t$. Time polynomial in $r$ and $\log q$ in their field model.\\
Theorem~\ref{thm:bounded-ratio} & NRT, all $s$ & All rates for $t\le\kappa p$ with fixed $\kappa$. Time polynomial in $n$ and $\log q$.\\
\bottomrule
\end{tabular*}
\end{table*}

\subsection{Proof outline}
For bounded $s$, the interpolation polynomial may involve derivatives of order up to $d$, including derivatives that were never transmitted. We require a correct prefix of length $h$ to contribute a zero of multiplicity at least $mh$ after substitution of the message polynomial, where $m$ is a common positive integer. To count the constraints for all possible prefix lengths, we use the weighted simplex of HKS. The error variable of order $v$ has weight $v$ in the simplex constraint and weight $d+1-v$ in the vanishing condition. Since the two weights sum to $d+1$ for every $v$, we can count the exponents of the error and derivative variables jointly. The lower bound in \eqref{eq:gf-free} and the upper bound in \eqref{eq:gf-conditions} share the factor $P(z)$. Comparing these bounds gives a finite criterion for the interpolation order.

In the Taylor recursion for an equation of order $h$, the coefficient of index $j$ can remain undetermined when $\binom jh=0$ in $\F_q$. For $t\le\kappa p$ there are at most $\kappa h$ such indices below $t$. In the nonlinear case we keep the undetermined coefficients as parameters. A match at any received entry is then a polynomial condition on these parameters. The product argument of R\'onyai, Babai and Ganapathy \cite{rbg} lets us select a collection of mismatch sets that includes every realizable set. Each set specifies a tentative prefix length in every column.

For large $s$, we use a linear differential equation of order $h$. Its solutions in $\F_q[X]_{<t}$, if any, form an affine space. The count of free Taylor coefficients bounds its dimension $a$ by $\kappa h$. Affine pruning (Section~\ref{sec:pruning}) avoids enumerating all $q^a$ solutions. Each nearby message is uniquely determined by its correct prefixes, whose total length is at least $t$. The corresponding equations in the $a$ free parameters thus have rank $a$. We examine the $\binom na$ sets of $a$ positions, solve the nonsingular systems and check the resulting candidates. The bit cost is $n^{a+O(1)}\operatorname{poly}(\log q)$, polynomial in $n$ and $\log q$ for fixed $a$.

To bound the list size in the linear case, we count how often distinct messages can match the same prefix. When $p\ge t$, a Hasse Wronskian bounds the sum of the dimensions of the subspaces of message differences that vanish on these prefixes. When $t>p$, distinct degrees can coincide modulo $p$, so the leading terms no longer guarantee that the Wronskian is nonzero. We group the degrees into intervals of length $p$, apply the Wronskian bound within each interval, and combine the resulting dimension estimates with suitable weights.

\smallskip\noindent\textit{Organization of the paper.}
Section~\ref{sec:prelim} reviews HRS codes in the NRT metric and proves an average-radius bound. Section~\ref{sec:pruning} shows how to recover nearby messages from an affine space without enumerating its elements. For $p\ge t$, we first treat fixed multiplicity in Sections~\ref{sec:interpolation} and~\ref{sec:decoding} (Theorem~\ref{thm:fixed-intro}), then allow $s$ to vary in Section~\ref{sec:variable} (Theorem~\ref{thm:uniform-intro}). Section~\ref{sec:fields} examines the field assumptions and the bit complexity of both decoders. In Section~\ref{sec:bounded-ratio} we prove Theorem~\ref{thm:bounded-ratio} for $t\le\kappa p$ and study the sharpness of the list size bounds. Section~\ref{sec:concl} discusses open questions.

\section{HRS Codes in the NRT Metric}\label{sec:prelim}
Two HRS codewords agree on the first $k$ entries of a column precisely when the difference of their message polynomials vanishes to order at least $k$ at the corresponding evaluation point. This relation between prefixes and root multiplicities gives the minimum distance of an HRS code. After recalling the Singleton and Johnson bounds, we use the same relation to bound the average distance of several distinct codewords from a common center when $p\ge t$.

We write $\NN$ for the nonnegative integers and take $\deg 0=-\infty$. Logarithms are natural unless the base is specified. Subscripts on $O$, $o$ and $\operatorname{poly}$ indicate the parameters held fixed. Bold letters denote vectors and matrices. Their entries are written in ordinary type.

\subsection{Hasse derivatives}
The Taylor coefficients at each evaluation point are the symbols of an HRS code. For $f(X)=\sum_{u\ge0}f_uX^u\in\F_q[X]$ and $i\ge0$, the $i$th Hasse derivative of $f$ is
\[
 \hder{i}f(X)=\sum_{u\ge i}\binom{u}{i}f_uX^{u-i}.
\]
The binomial coefficients are taken in $\F_q$. For an indeterminate $T$, the binomial theorem gives
\begin{align}
 f(X+T)&=\sum_{i\ge0}\hder{i}f(X)T^i,\label{eq:taylor}\\
 \hder{u}(\hder{v}f)&=\binom{u+v}{u}\hder{u+v}f,\label{eq:composition}\\
 \hder{k}(fg)&=\sum_{i=0}^k\hder{i}f\,\hder{k-i}g\label{eq:product}
\end{align}
for all $f,g\in\F_q[X]$. In particular, $(X-\alpha)^h$ divides $f$ if and only if $\hder{i}f(\alpha)=0$ for $0\le i<h$.

In the interpolation step, for each possible prefix length $h$, we provisionally take the first $h$ received entries at $\alpha$ to be the values $\hder{i}f(\alpha)$ for $0\leq i < h$. We treat the derivatives at $\alpha+T$ as variables.
Expanding back from $\alpha+T$ to $\alpha$ gives the required relation and the order of the truncation error.

\begin{lemma}\label{lem:reverse}
For $d\ge i\ge0$, $\alpha\in\F_q$, and $f\in\F_q[X]$,
\begin{equation}\label{eq:reverse}
 \sum_{j=i}^d\binom ji(-T)^{j-i}\hder{j}f(\alpha+T)
 \equiv\hder{i}f(\alpha)\pmod{T^{d+1-i}}.
\end{equation}
\end{lemma}
\begin{proof}
Apply \eqref{eq:taylor} to $g=\hder{i}f$, with center $\alpha+T$ and increment $-T$. Equation~\eqref{eq:composition} gives
\[
 g(\alpha)=\sum_{k\ge0}(-T)^k\binom{i+k}{i}\hder{i+k}f(\alpha+T).
\]
Every omitted term with $k>d-i$ is divisible by $T^{d+1-i}$.
\end{proof}

\subsection{The NRT distance and the HRS evaluation map}\label{subsec:hrs}
We order the rows by increasing derivative order. Thus an error in the first row of a column contributes $s$ to the distance, and an error confined to the last row contributes only $1$. More precisely, the NRT weight of a column $\mathbf v=(v_1,\ldots,v_s)^{\mathsf T}\in\F_q^s$ is
\[
 \wt(\mathbf v)=
 \begin{cases}
  0,&\mathbf v=\mathbf 0,\\
  s-\min\{i:1\le i\le s,\ v_i\ne0\}+1,&\mathbf v\ne\mathbf 0.
 \end{cases}
\]
For matrices $\mathbf U=(u_{ij}),\mathbf V=(v_{ij})\in\Mat_{s\times r}(\F_q)$, write $\mathbf u^{(j)},\mathbf v^{(j)}$ for their respective $j$th columns. The matrix weight and distance are
\begin{align*}
 \wt(\mathbf U)&=\sum_{j=1}^r\wt\bigl(\mathbf u^{(j)}\bigr),\\
 \dn(\mathbf U,\mathbf V)&=\wt(\mathbf U-\mathbf V)
 =\sum_{j=1}^r\wt\bigl(\mathbf u^{(j)}-\mathbf v^{(j)}\bigr).
\end{align*}
Equivalently, let $i_j=\min\bigl(\{i:u_{ij}\ne v_{ij}\}\cup\{s+1\}\bigr)$ be the first row of disagreement, with $i_j=s+1$ if the columns coincide. Then
\[
 \dn(\mathbf U,\mathbf V)=\sum_{j=1}^r(s+1-i_j).
\]
Only the entries preceding the first disagreement count toward agreement. This convention agrees with \cite{gz,glz}. In the terminology of poset metrics, the $r$ columns form disjoint chains of length $s$, each ordered from the last row to the first \cite{bgl,posetbook}.

For HRS codes the length of each correct prefix counts consecutive Hasse derivatives, beginning with the function value.

\begin{definition}
Let $\pts=(\alpha_1,\ldots,\alpha_r)$ be a list of distinct elements of $\F_q$ and let $1\le t\le n=rs$. The evaluation map and the HRS code are given by
\begin{align*}
 \EV(f)&=\bigl(\hder{i}f(\alpha_j)\bigr)_{\substack{0\le i<s\\1\le j\le r}},\\
 \HRS_t(\pts,s)&=\{\EV(f):f\in\F_q[X]_{<t}\}.
\end{align*}
For a received matrix $\recv=(y_{i+1,j})$, let $\mu_j(f,\recv)$ be the largest integer $0\le h\le s$ for which
\[
 \hder{i}f(\alpha_j)=y_{i+1,j}\qquad(0\le i<h).
\]
The NRT agreement of $f$ with $\recv$ is $\agr(f,\recv)=\sum_{j=1}^r\mu_j(f,\recv)$.
\end{definition}
Since column $j$ contributes $s-\mu_j(f,\recv)$ to the distance, we have
\begin{equation}\label{eq:agreement}
 \dn(\recv,\EV(f))=rs-\agr(f,\recv).
\end{equation}
The prefix lengths depend on the unknown message. Once prefixes of total length $t$ are specified, at most one message is consistent with them. This follows from the MDS property below, which is the all-ones multiplier case of Can and Horowitz \cite[Theorem~1.2]{ch}.

\begin{proposition}\label{prop:mds}
The code $\HRS_t(\pts,s)$ has dimension $t$ and minimum NRT distance $rs-t+1$.
\end{proposition}

\subsection{Singleton and Johnson bounds for list decoding}\label{subsec:Johnson}
To see how the Singleton bound limits list decoding, call a code $(e,L)$-list decodable if every NRT ball of radius $e$ contains at most $L$ codewords. Projecting onto column prefixes gives a lower bound on the required list size for any code of cardinality $q^t$.
\begin{proposition}\label{prop:singleton}
Let $C\subseteq\Mat_{s\times r}(\F_q)$ have cardinality $q^t$, and let $n=rs$. For every integer $0\le e\le n$, there is a center $\recv$ such that
\[
 |\{\mathbf c\in C:\dn(\mathbf c,\recv)\le e\}|\ge q^{t-(n-e)}.
\]
Consequently, a radius $e\ge n-t+\delta n$ with fixed $\delta>0$ requires a list of size at least $q^{\delta n}$.
\end{proposition}
\begin{proof}
Choose integers $0\le u_j\le s$ with sum $n-e$ and keep the first $u_j$ entries in column $j$. There are at most $q^{n-e}$ possible projections. Hence at least $q^{t-(n-e)}$ codewords share one projection. Complete their common prefixes arbitrarily to a matrix $\recv$. Each of these codewords is at distance at most $\sum_j(s-u_j)=e$ from $\recv$.
\end{proof}

In particular, if $C$ is $(e,L)$-list decodable, Proposition~\ref{prop:singleton} gives $q^{t-n+e}\le L$, and hence
\[
 e\le n-t+\log_q L.
\]
For $L\le n^\gamma$ with $\gamma$ independent of $n$ this implies
\[
 \frac en\le 1-R+\frac{\gamma\log_q n}{n},\qquad R=\frac tn .
\]
The last term tends to zero uniformly for $q\ge2$. Thus $1-R$ is the limiting upper bound on the relative radius for lists of polynomial size in $n$. At $e=n-t$ the projection argument gives only the trivial lower bound $L\ge1$.

A complementary question is how many codewords can lie in a ball when only the minimum distance $D$ is known. Write $\delta=D/n$ and put
\[
 \theta=1-\frac1s\sum_{h=1}^s q^{-h}.
\]
Barg and Purkayastha \cite[Lemma~2.2]{bp07} proved a constant-weight bound as part of their derivation of the Bassalygo--Elias bound for ordered codes. See also \cite[Lemma~2.6]{bp09}. Reversing the order in each block turns their suffixes into our prefixes. In our notation, the number $L$ of codewords at distance exactly $w$ from a common center satisfies
\[
 L\le \frac{D}{D-2w+w^2/(n\theta)}
 \qquad\text{if }D>2w-\frac{w^2}{n\theta}.
\]

We give the short argument for a whole ball, since list decoding allows the distances to vary. Let $L>0$ codewords lie within distance $e$ of $\recv$, and let $\bar w$ be their mean distance from $\recv$. Let $x_{j,h}$ count the codewords whose length-$h$ prefix in column $j$ differs from that of $\recv$. Then $\sum_{j,h}x_{j,h}=L\bar w$. Among the $L^2$ ordered pairs, at least
\[
 (L-x_{j,h})^2+\frac{x_{j,h}^2}{q^h-1}
\]
agree on that prefix, by Cauchy--Schwarz applied to the $q^h-1$ other tuples. The NRT distance counts the prefixes on which two words differ. Summing over $1\le j\le r$ and $1\le h\le s$ and applying Cauchy--Schwarz again gives
\begin{align*}
 D L(L-1)
 &\le \sum_{j,h}\left(2Lx_{j,h}-\frac{x_{j,h}^2}{1-q^{-h}}\right)\\
 &\le L^2\left(2\bar w-\frac{\bar w^2}{n\theta}\right),
 \qquad \sum_{j,h}(1-q^{-h})=n\theta.
\end{align*}
For $\bar w\le e\le n\theta$ the last expression is at most $L^2(2e-e^2/(n\theta))$. Thus, for $e\le n\theta$ and $D>2e-e^2/(n\theta)$, the same list bound holds with $w$ replaced by $e$. For $0<\delta\le\theta$, this gives the relative radius condition
\[
 \frac en<J_{\rm BP}(\delta):=\theta\left(1-\sqrt{1-\frac{\delta}{\theta}}\right).
\]

Gu, Lei and Zhang \cite[Theorem~III.2]{glz} used the Hamming distance $d_H$ on the $n$ individual entries. Since $d_H\le\dn\le s d_H$, an NRT ball of radius $e$ lies in a Hamming ball of radius $e$, and the minimum Hamming distance is at least $D/s$. Writing $\beta=1-1/q$, their bound gives $L\le(q-1)n$ for $0<\delta\le\beta$ and
\[
 \frac en<J_{\rm GLZ}(\delta):=\beta\left(1-\sqrt{1-\frac{\delta}{s\beta}}\right).
\]
For $s=1$ both expressions give the usual $q$-ary Johnson radius. For $s\ge2$ and $0<\delta\le\beta\le\theta$, rationalizing the two expressions gives
\[
 J_{\rm GLZ}(\delta)<\frac{\delta}{s}\le\frac{\delta}{2}<J_{\rm BP}(\delta).
\]

\subsection{An average-radius bound from column prefixes}\label{subsec:average}

The Johnson bounds use only the minimum distance of the code. For HRS codes, we can also use the degrees of the message polynomials to control how often several codewords match the same prefix of the received matrix. We use the agreement argument of Chen and Zhang~\cite{cz}, following the proof of \cite[Lemma~5.2]{ghkss}. For the general formulation in terms of subspace designs, see \cite[Theorem~2.7]{ggh}.

Throughout this subsection assume $p\ge t$. For $1\le j\le r$ and $1\le k\le s$, set
\[
 H_{j,k}=\{g\in\F_q[X]_{<t}:(X-\alpha_j)^k\mid g\}.
\]
Two messages agree on the first $k$ entries of column $j$ precisely when their difference belongs to $H_{j,k}$. We first estimate the sum of the intersection dimensions over all $n$ prefixes, including the nested prefixes in each column.

\begin{lemma}\label{lem:prefix-dim}
Let $p\ge t$ and let $V\subseteq\F_q[X]_{<t}$ be a subspace of dimension $d\ge1$. For any basis $g_1,\ldots,g_d$ of $V$, the Hasse Wronskian
\[
 W(X)=\det\mathbf W(X),\quad
 \mathbf W(X)=\bigl(\hder{i}g_a(X)\bigr)_{0\le i<d,\,1\le a\le d}
\]
is nonzero. Moreover, with $A_d=t-1+(r-1)(d-1)/2$,
\[
 \sum_{j=1}^r\sum_{k=1}^s\dim(V\cap H_{j,k})
 \le d A_d.
\]
\end{lemma}

\begin{proof}
A change of basis multiplies $W$ by a nonzero scalar. By elimination on the coefficients, choose a basis with distinct degrees $m_1<\cdots<m_d<t$. The coefficient of $X^{\sum_a m_a-\binom d2}$ in $W$ is the product of the leading coefficients of the $g_a$ times
\[
 \det\biggl(\binom{m_a}{i}\biggr)_{0\le i<d,\,1\le a\le d}
 =\frac{\prod_{a<b}(m_b-m_a)}{\prod_{i=0}^{d-1}i!}\ne0 .
\]
Indeed, $\binom{X}{i}$ has degree $i$ and leading coefficient $1/i!$, so the equality follows from the Vandermonde determinant. All factors are nonzero since $d\le t\le p$ and the $m_a$ are distinct integers in $[0,p-1]$. In particular, $W\ne0$ and $\deg W\le d(t-1)-\binom d2$.

Now fix $j$. By elimination on the Taylor coefficients at $\alpha_j$, choose a basis of $V$ with strictly increasing orders of vanishing $v_1,\ldots,v_d$ at this point. A nonzero linear combination has order equal to the least order among the terms with nonzero coefficients. Thus $\dim(V\cap H_{j,k})$ is the number of $a$ with $v_a\ge k$, and
\[
 \sum_{k=1}^s\dim(V\cap H_{j,k})
 =\sum_{a=1}^d\min\{s,v_a\}
 \le \operatorname{ord}_{\alpha_j} W+\binom d2 .
\]
Indeed, a nonzero entry in row $i$ and column $a$ of $\mathbf W$ has order at least $v_a-i$. Every nonzero term therefore has order at least $\sum_a v_a-\binom d2$. The order of $W$ is independent of this local basis. Since $\sum_j\operatorname{ord}_{\alpha_j} W\le\deg W$, summing gives
\begin{align*}
 \sum_{j,k}\dim(V\cap H_{j,k})
 &\le\deg W+r\binom d2\\
 &\le d(t-1)+(r-1)\binom d2=d A_d .\qedhere
\end{align*}
\end{proof}

For a fixed center $\recv$, each correct prefix of length $k$ also gives a match at each shorter length. Counting these matches separately makes the total number of matched prefixes exactly the NRT agreement. This gives the following bound on the average distance to $\recv$.

\begin{theorem}\label{thm:average}
Let $p\ge t$ and let $L\ge1$ be an integer. For any $L+1$ distinct messages $f_0,\ldots,f_L\in\F_q[X]_{<t}$ and any $\recv\in\Mat_{s\times r}(\F_q)$,
\[
 \begin{gathered}
 \frac{1}{L+1}\sum_{i=0}^{L}\dn(\recv,\EV(f_i))\narrowbreak
 \ge \frac{L}{L+1}
 \left(n-t+1-\frac{(r-1)(L-1)}2\right).
 \end{gathered}
\]
Every NRT ball of integer radius strictly below the right-hand side contains at most $L$ codewords.
\end{theorem}

\begin{proof}
For a nonempty set $\mathcal P$ of $M$ messages, let $c_{j,k}$ count its members that match the first $k$ entries of column $j$ of $\recv$. Count all matches after the first at each prefix by setting
\[
 E(\mathcal P)=\sum_{j=1}^r\sum_{k=1}^s\max\{c_{j,k}-1,0\}.
\]
A singleton has $E(\mathcal P)=0$. For $M\ge2$, let $d$ be the affine dimension of $\mathcal P$. We prove by induction on $M$ that $E(\mathcal P)\le(M-1)A_d$, with $A_d$ as in Lemma~\ref{lem:prefix-dim}.

Choose an affine basis $g_0,\ldots,g_d$ from $\mathcal P$. Let $U_i$ be the affine span of $g_0,\ldots,g_i$ and put $U_{-1}=\varnothing$. The sets
\[
 \mathcal P_i=\mathcal P\cap(U_i\setminus U_{i-1}),\qquad 0\le i\le d,
\]
partition $\mathcal P$ into $d+1$ nonempty groups. Any choice of one message from each of several distinct groups is affinely independent. Indeed, in increasing order of the group indices, each new message lies outside the affine span of those already chosen.

Let $b_{j,k}$ be the number of groups containing a match at $(j,k)$. If $b_{j,k}>0$, choose one such match from each of these groups. Their differences from the first chosen message span a space of dimension $b_{j,k}-1$ contained in $V\cap H_{j,k}$, where $V$ is the direction space of $U_d$. The within-group counts of repeated matches at this prefix sum to $c_{j,k}-b_{j,k}$. This leaves $\max\{b_{j,k}-1,0\}\le\dim(V\cap H_{j,k})$ repeated matches to count across groups. By induction, the monotonicity of $A_d$ and Lemma~\ref{lem:prefix-dim},
\begin{align*}
 E(\mathcal P)
 &=\sum_{i=0}^d E(\mathcal P_i)
    +\sum_{j=1}^r\sum_{k=1}^s\max\{b_{j,k}-1,0\}\\
 &\le \sum_{i=0}^d (|\mathcal P_i|-1)A_d+dA_d
 =(M-1)A_d .
\end{align*}
For $\mathcal P=\{f_0,\ldots,f_L\}$ we have $d\le L$ and $A_d\le t-1+(r-1)(L-1)/2=A_L$. There are $n$ prefixes, so
\[
 \sum_{i=0}^L\agr(f_i,\recv)=\sum_{j,k}c_{j,k}
 \le n+E(\mathcal P)\le n+L A_L .
\]
Subtracting from $(L+1)n$ and using \eqref{eq:agreement} proves the average distance bound. If all $L+1$ messages were in a ball of smaller radius, their average distance would be smaller as well.
\end{proof}

\section{Pruning an Affine Candidate Space}\label{sec:pruning}
The average-radius bound limits the number of nearby messages but gives no procedure for finding them. Suppose, as in the linear decoder of Section~\ref{sec:variable}, that we know an affine space of dimension $h$ containing every message within distance $e$ of $\recv$. We call the problem of finding exactly those messages in the space \emph{affine pruning}.

Testing all $q^h$ messages takes time exponential in $\log q$ even when $h=1$. For $0\le e\le n-t$, it suffices to try the $\binom nh$ choices of $h$ received entries. For fixed $h$, this gives a deterministic algorithm with bit complexity polynomial in $n$ and $\log q$ over any finite field.

\subsection{Recovery from independent equations}\label{subsec:pruning}
Consider the line $f=f_0+ag$, where $a\in\F_q$, $g\ne0$ and $\deg f_0,\deg g<t$. A correct entry of order $i$ at $\alpha_j$ with $\hder{i}g(\alpha_j)\ne0$ determines the coefficient
\[
 a=\frac{y_{i+1,j}-\hder{i}f_0(\alpha_j)}{\hder{i}g(\alpha_j)}.
\]
For each message on this line within distance $e\le n-t$, at least one such entry occurs in its correct prefixes. Otherwise $g$ would vanish at the evaluation points with total multiplicity at least $n-e\ge t$. We can therefore try each entry with nonzero denominator and check the distance of the resulting candidate.

In dimension $h$, the equations from the correct prefixes have rank $h$. The positions of the $h$ independent rows need not themselves form prefixes.

\begin{lemma}\label{lem:affine-pruning}
Let $1\le t\le n=rs$ and let
\[
 \mathcal S=f_0+\operatorname{span}_{\F_q}\{g_1,\ldots,g_h\}
 \subseteq\F_q[X]_{<t}
\]
be given by $f_0$ and linearly independent polynomials $g_1,\ldots,g_h$, where $0\le h\le t$. For a received matrix $\recv$ and an integer $0\le e\le n-t$, the set
\[
 \{f\in\mathcal S:\dn(\recv,\EV(f))\le e\}
\]
has at most $\binom nh$ elements and can be computed deterministically in
\[
 n^{h+O(1)}\operatorname{poly}(\log q)
\]
bit operations over any finite field $\F_q$.
\end{lemma}
\begin{proof}
When $h=0$, it suffices to test $f_0$. For $h\ge1$, write $f=f_0+\sum_{k=1}^h a_k g_k$. Agreement at the entry of derivative order $i$ in column $j$ gives the equation
\[
 \sum_{k=1}^h a_k\hder{i}g_k(\alpha_j)
 =y_{i+1,j}-\hder{i}f_0(\alpha_j).
\]
Let $\mathbf M$ and $\mathbf b$ be the coefficient matrix and right-hand side of these $n$ equations, with rows indexed by $(i,j)$ for $0\le i<s$ and $1\le j\le r$. For each set $I$ of $h$ rows with $\mathbf M_I$ nonsingular, solve $\mathbf M_I\mathbf a=\mathbf b_I$. Collect the distinct vectors $\mathbf a=(a_1,\ldots,a_h)^{\mathsf T}$ before testing distances.

Fix a polynomial $f\in\mathcal S$ at distance at most $e$. Put $\mu_j=\mu_j(f,\recv)$. The set of positions in its correct prefixes,
\[
 T_f=\{(i,j):0\le i<\mu_j,\ 1\le j\le r\},
\]
has size $\sum_j\mu_j\ge n-e\ge t$. If $\mathbf M_{T_f}$ had rank less than $h$, a nonzero vector $\mathbf u=(u_1,\ldots,u_h)^{\mathsf T}$ in its kernel would give a nonzero polynomial
\[
 g=\sum_{k=1}^h u_k g_k\in\F_q[X]_{<t}
\]
with $\hder{i}g(\alpha_j)=0$ for every $0\le i<\mu_j$. The multiplicity criterion would then give
\[
 \prod_{j=1}^r(X-\alpha_j)^{\mu_j}\mid g,
 \qquad \sum_j\mu_j\ge t>\deg g,
\]
a contradiction. Hence $T_f$ contains a set of $h$ independent rows. Solving on those rows recovers $f$, and the distance test discards every polynomial outside the ball. This rank argument uses all the lower derivatives in each correct prefix. Agreement at $t$ arbitrary isolated positions need not determine a message.

Each of the $\binom nh$ row sets yields at most one candidate, proving the list bound. Evaluating $f_0,g_1,\ldots,g_h$ at the $r$ points by Horner's rule modulo $T^s$ costs $O((h+1)nt)$ field operations. Each row set takes $O(h^3)$ operations for elimination and at most $O(nt)$ more to form and evaluate a candidate. Scanning the columns takes $O(n)$ comparisons. Sorting the coefficient vectors removes duplicates before the distance tests. Since $h\le t\le n$ and $\log\binom nh\le n$, the total bit cost is $n^{h+O(1)}\operatorname{poly}(\log q)$.
\end{proof}

\begin{algobox}{Pruning an affine HRS candidate space}\label{alg:prune}
\textbf{Input.} The evaluation points $\pts$, the parameters $s,t$, a received matrix $\recv$, a radius $0\le e\le n-t$, and $f_0,g_1,\ldots,g_h$ as in Lemma~\ref{lem:affine-pruning}.\\
\textbf{Output.} All distinct $f\in\mathcal S$ with $\dn(\recv,\EV(f))\le e$.
\begin{enumerate}
\item If $h=0$, test $f_0$ and return either $\{f_0\}$ or the empty set.
\item For $0\le i<s$, $1\le j\le r$ and $1\le k\le h$, form $\mathbf M$ and $\mathbf b$ with entries
\[
  M_{(i,j),k}=\hder{i}g_k(\alpha_j),\qquad
  b_{(i,j)}=y_{i+1,j}-\hder{i}f_0(\alpha_j).
\]
\item Initialize $\mathcal C=\varnothing$. For each set $I$ of $h$ rows with $\mathbf M_I$ nonsingular, solve $\mathbf M_I\mathbf a=\mathbf b_I$ and insert $\mathbf a$ into $\mathcal C$.
\item For each distinct $\mathbf a\in\mathcal C$, form $f=f_0+\sum_{k=1}^h a_k g_k$. Return exactly those $f$ with $\dn(\recv,\EV(f))\le e$.
\end{enumerate}
\end{algobox}

In Example~\ref{ex:decoding}, the affine plane contains $19^2=361$ messages. The $193$ nonsingular pairs of rows give only five distinct candidates. Two pass the distance test.

\subsection{The size of the output list}
Many row sets can give the same message. To bound the list size, we count prefixes on which agreement reduces the affine dimension. The argument is related to the pruning method of Kopparty, Ron-Zewi, Saraf and Wootters \cite{krsw}.

\begin{lemma}\label{lem:affine-list}
For $\mathcal S$ and $e$ as in Lemma~\ref{lem:affine-pruning}, the number of messages in $\mathcal S$ at distance at most $e$ from $\recv$ is at most
\[
 \left(\frac{n}{n-e-t+1}\right)^h .
\]
\end{lemma}
\begin{proof}
Write $a=n/(n-e-t+1)\ge1$ and argue by induction on $h$. The bound holds for $h=0$. For $h>0$ choose a nonzero direction $g$ of $\mathcal S$, and let $v_j$ be the multiplicity of $\alpha_j$ as a root of $g$. Among the $n$ prefixes $(j,k)$ with $1\le j\le r$ and $1\le k\le s$, consider those with $k>v_j$. Requiring agreement on such a prefix excludes the direction $g$, so the intersection with $\mathcal S$ is empty or has dimension at most $h-1$. By induction each such prefix is matched by at most $a^{h-1}$ messages in the ball.

Every message $f$ in the ball matches at least
\[
 \sum_j\max\{0,\mu_j(f,\recv)-v_j\}
 \ge n-e-\deg g\ge n-e-t+1
\]
of these prefixes. Counting pairs of messages and matched prefixes gives at most $na^{h-1}/(n-e-t+1)=a^h$ messages.
\end{proof}

At $e=\lfloor n-t-\varepsilon n\rfloor\ge0$, Lemma~\ref{lem:affine-list} gives at most $\varepsilon^{-h}$ outputs since $n-e-t+1>\varepsilon n$. Algorithm~\ref{alg:prune} still examines $\binom nh$ row sets.

For $\ell=\lceil4/\varepsilon\rceil$ and $s\ge\lceil4\ell/\varepsilon\rceil$, the linear decoder gives $h\le\ell-1$ if $p\ge t$ (Section~\ref{sec:variable}) and $h\le\kappa(\ell-1)$ if $t\le\kappa p$ (Section~\ref{sec:bounded-ratio}). Thus pruning takes $n^{O(\kappa/\varepsilon)}\operatorname{poly}(\log q)$ bit operations by Lemma~\ref{lem:affine-pruning}.

For small $t$, Algorithm~\ref{alg:fixed} prunes the full message space with $h=t$. When $t$ grows and $s$ is fixed, we restrict the search by the interpolation method of the next section.

\section{Hidden-Derivative Interpolation}\label{sec:interpolation}
Two messages with the same total NRT agreement may have different correct prefix lengths in every column. We seek one differential equation satisfied by all messages with agreement at
least the prescribed threshold. We therefore impose interpolation conditions for every possible prefix length at each point. Proposition~\ref{prop:interpolation} gives explicit conditions under which the available coefficients outnumber these constraints over any finite field.

In this section $t$ is the dimension used for interpolation. Section~\ref{sec:decoding} will also apply the result at a larger auxiliary dimension. Fix a rate lower bound $0<R_0\le1$ and a constant $\eta>0$. We take the target agreement to be
\begin{equation}\label{eq:target-agreement}
 A_*=(1+\eta)t.
\end{equation}
The parameters $d\ge s$, $m\ge1$ and $W\ge1$ will depend only on $s,R_0,\eta$. Here $d$ is the highest derivative order allowed in the equation. Since $d\ge s$, some of the variables represent derivatives that were never transmitted.

\subsection{The interpolation space}
Consider a monomial $X^a\prod_{i=0}^d Y_i^{b_i}$ and substitute $Y_i=\hder{i}f(X)$, where $\deg f<t$. Since $\deg\hder{i}f\le t-1-i$ for $i<t$ and $\hder{i}f=0$ for $i\ge t$, every surviving monomial has degree at most
\[
 a+\sum_{i=0}^d(t-1-i)b_i
 \le a+t\sum_{i=0}^d b_i.
\]
Using the common weight $t$ simplifies the count. For fixed exponents of $Y_1,\ldots,Y_d$, the remaining degree available for $X$ and $Y_0$ depends only on the sum of those exponents. The bound on the total degree in the $Y_i$ will then be independent of $t$.

For a nonzero $Q\in\F_q[X,Y_0,\ldots,Y_d]$, we define the total degree in the $Y_i$ and the weighted degree, respectively, by
\begin{align*}
 \deg_{Y_0,\ldots,Y_d} Q &= \max\sum_{i=0}^d b_i,\\
 \wdeg_{(1,t,\ldots,t)} Q &= \max\left(a+t\sum_{i=0}^d b_i\right),
\end{align*}
where both maxima range over the monomials $X^a\prod_iY_i^{b_i}$ with nonzero coefficient in $Q$. Both degrees of the zero polynomial are $-\infty$.

We also restrict the use of higher derivatives to control the number of local equations. Write $\mathbf b=(b_1,\ldots,b_d)$ and $|\mathbf b|=\sum_{i=1}^d b_i$. The allowed exponents of $Y_1,\ldots,Y_d$ form the set
\[
 \Lambda_d(W)=\left\{\mathbf b\in\NN^d:\sum_{i=1}^d i b_i\le W\right\}.
\]
We take as interpolation monomials
\begin{equation}\label{eq:monomial-space}
 \mathcal M=\left\{X^aY_0^{b_0}\prod_{i=1}^d Y_i^{b_i}\,\middle|\,
 \begin{gathered}
 a,b_0\in\NN,\quad \mathbf b\in\Lambda_d(W)\\
 a+t(b_0+|\mathbf b|)<mA_*
 \end{gathered}\right\}.
\end{equation}
We seek a nonzero polynomial $Q$ in the $\F_q$-linear span of $\mathcal M$. For every $f\in\F_q[X]_{<t}$, the weights give
\begin{equation}\label{eq:degree-after-evaluation}
 \deg Q(X,f,\hder{1}f,\ldots,\hder{d}f)<mA_*.
\end{equation}
By \eqref{eq:degree-after-evaluation}, it suffices to obtain at least $mA_*$ zeros from the correct prefixes, counted with multiplicity, to force the substituted polynomial to vanish identically.

\subsection{Constraints for every possible correct prefix}
Fix a column at $\alpha$ and denote its entries, in order, by $y_0,\ldots,y_{s-1}$. Suppose for the moment that the first $h$ entries are correct. Lemma~\ref{lem:reverse} suggests measuring the discrepancy between $y_i$ and the truncated Taylor expansion back to $\alpha$. For $1\le h\le s$, put
\begin{equation}\label{eq:E-coordinates}
 E_i=\sum_{j=i}^d\binom ji(-T)^{j-i}Y_j-y_i,
 \qquad 0\le i<h.
\end{equation}
For fixed $T,Y_h,\ldots,Y_d$, the change from $Y_0,\ldots,Y_{h-1}$ to $E_0,\ldots,E_{h-1}$ is triangular with ones on the diagonal. Its inverse tells us how much each occurrence of $Y_j$ with $j\ge h$ raises the power of $T$. We will use this information to count the constraints.

\begin{lemma}\label{lem:inverse}
For $0\le i<h$, the inverse of \eqref{eq:E-coordinates} is
\begin{align}
 Y_i={}&\sum_{v=i}^{h-1}\binom vi T^{v-i}(y_v+E_v)\notag\\
 &+\sum_{j=h}^d(-1)^{j-h}\binom ji
             \binom{j-i-1}{h-i-1}T^{j-i}Y_j.\label{eq:inverse}
\end{align}
In particular, the coefficient of each $Y_j$ with $j\ge h$ in the expression for $Y_i$ is divisible by $T^{j-i}$.
\end{lemma}
\begin{proof}
The triangular matrix with entries $\binom ji(-T)^{j-i}$ for $0\le i\le j<h$ has inverse with entries $\binom jiT^{j-i}$. Multiplying the two matrices gives this identity by the binomial theorem. For $j\ge h$, the coefficient of $Y_j$ in the expression for $Y_i$ is therefore
\[
 -\sum_{v=i}^{h-1}\binom vi\binom jv(-1)^{j-v}T^{j-i}.
\]
Use $\binom vi\binom jv=\binom ji\binom{j-i}{v-i}$ and the finite alternating-sum identity
\[
 \sum_{u=0}^M(-1)^u\binom Nu=(-1)^M\binom{N-1}{M}
 \qquad(0\le M<N)
\]
to obtain \eqref{eq:inverse}. The computation is an identity over the integers and remains valid after reduction to any characteristic.
\end{proof}

Let $\widetilde Q_{\alpha,h}$ be the polynomial obtained from $Q$ by substituting $X=\alpha+T$ and \eqref{eq:inverse}. When the prefix is correct, each $E_i$ contributes a factor of $T^{d+1-i}$ by Lemma~\ref{lem:reverse}. To ensure divisibility by $T^{mh}$, we set to zero every coefficient for which these factors and the explicit power of $T$ give a smaller exponent. Writing $[M]P$ for the coefficient of a monomial $M$ in $P$, we impose
\begin{equation}\label{eq:local-conditions}
 \begin{gathered}
 \bigl[T^aE_0^{e_0}\cdots E_{h-1}^{e_{h-1}}Y_h^{c_h}\cdots Y_d^{c_d}\bigr]
       \widetilde Q_{\alpha,h}=0\\
 \text{whenever}\quad
 a+\sum_{i=0}^{h-1}(d+1-i)e_i<mh.
 \end{gathered}
\end{equation}
These conditions are homogeneous and linear in the coefficients of $Q$. We impose them for every pair $(\alpha,h)$ with $\alpha$ an entry of $\pts$ and $1\le h\le s$. The next lemma gives the contribution of one correct prefix to the total multiplicity.

\begin{lemma}\label{lem:local}
Suppose $Q$ satisfies \eqref{eq:local-conditions} at $(\alpha,h)$. If
\[
 \hder{i}f(\alpha)=y_i\qquad(0\le i<h),
\]
then
\[
 (X-\alpha)^{mh}\mid Q(X,f,\hder{1}f,\ldots,\hder{d}f).
\]
\end{lemma}
\begin{proof}
Substitute $Y_j=\hder{j}f(\alpha+T)$ in \eqref{eq:E-coordinates}. By Lemma~\ref{lem:reverse} and the assumed agreement, $T^{d+1-i}$ divides $E_i$ for each $i<h$. Every term left by \eqref{eq:local-conditions} is therefore divisible by $T^{mh}$. Replacing $T$ by $X-\alpha$ proves the claim.
\end{proof}

For a given $f$, we apply the lemma once in each column with $\mu_j(f,\recv)>0$, taking $h=\mu_j(f,\recv)$. The shorter prefixes at the same point give weaker divisibility conditions. Their multiplicities cannot be added.

The following calculation shows why the change of coordinates matters. Cancellation of the terms of weight $8$ will allow us to certify multiplicity $18$ after squaring. Example~\ref{ex:decoding} uses the same column in a complete decoding problem.

\begin{example}\label{ex:local}
Work over $\F_{19}$ with $s=10$, $t=12$ and $\pts=(0,1,4,-1,-4)$. The received column at $\alpha=0$ consists of ten zeros. The polynomial
\[
 f(X)=X^9+X^{10}+X^{11}
\]
agrees with its first nine entries and disagrees with the tenth. Take $h=9$, $d=10$ and $m=2$. We check \eqref{eq:local-conditions} at $(0,9)$ for
\[
 Q=Q_0^2,\qquad Q_0(X,Y_0,Y_1,Y_2)=2XY_2-8Y_1-3X^{10}.
\]
The highest transmitted order is $9$, so $Y_{10}$ represents an untransmitted derivative.

Since $X=T$ and $y_0=\cdots=y_8=0$, the terms involving $Y_9$ in the expansions of $Y_1$ and $Y_2$ in \eqref{eq:inverse} are $9T^8Y_9$ and $\binom92 T^7Y_9$, respectively. In $2TY_2-8Y_1$ these terms cancel because $2\binom92=8\cdot9$. Collecting the remaining terms gives
\[
 \widetilde Q_{0,9}
 =\left(\sum_{i=1}^8 i(i-9)T^{i-1}E_i+10T^9Y_{10}-3T^{10}\right)^2.
\]
For instance, the coefficient of $T^9Y_{10}$ inside the parentheses is $8\cdot10\binom87-2\binom{10}2\binom76=10$ by \eqref{eq:inverse}. In the weight used in \eqref{eq:local-conditions}, each $T^{i-1}E_i$ has weight $(i-1)+(11-i)=10$, while $T^9Y_{10}$ has weight $9$. Squaring leaves no term of weight less than $18=mh$. Lemma~\ref{lem:local} therefore gives divisibility by $X^{18}$.

In fact, the multiplicity is exactly $18$. On a monomial $X^i$ with $i\ge1$, the operator $2X\hder{2}-8\hder{1}$ gives $i(i-9)X^{i-1}$. Hence in $\F_{19}[X]$ we have
\begin{align*}
 Q_0(X,f,\hder{1}f,\hder{2}f)&=10X^9,\\
 Q(X,f,\ldots,\hder{10}f)&=5X^{18}.
\end{align*}
We have checked the local condition at one point for one prefix length. The global interpolation step must impose \eqref{eq:local-conditions} for every point and every possible length.
\end{example}

\subsection{Counting coefficients and constraints}
The weights in \eqref{eq:local-conditions} give a lower bound on the order of vanishing after substitution of a message with the prescribed prefix. To count the terms that can occur, we also need to track the derivative indices in \eqref{eq:monomial-space}. In \eqref{eq:inverse}, a change of index from $i$ to $v$ introduces the factor $T^{v-i}$. This accounts for the negative sign of the weight of $T$ in the following calculation.

\begin{lemma}\label{lem:support}
Let $Q$ be supported on $\mathcal M$. Every monomial
\[
 T^a E_0^{e_0}\cdots E_{h-1}^{e_{h-1}}Y_h^{c_h}\cdots Y_d^{c_d}
\]
that occurs in $\widetilde Q_{\alpha,h}$ satisfies
\begin{equation}\label{eq:support-budget}
 -a+\sum_{v=0}^{h-1}ve_v+\sum_{j=h}^d jc_j\le W.
\end{equation}
\end{lemma}
\begin{proof}
Assign weights $-1$, $v$ and $j$ to $T$, $E_v$ and $Y_j$, respectively, for $0\le v<h\le j\le d$. In \eqref{eq:inverse}, both $T^{v-i}E_v$ and $T^{j-i}Y_j$ have weight $i$, while $T^{v-i}y_v$ has weight $i-v\le i$. The terms of $(\alpha+T)^u$ have nonpositive weight. Thus every term arising from $X^u\prod_iY_i^{b_i}\in\mathcal M$ has weight at most $\sum_{i=1}^d i b_i\le W$.
\end{proof}

The local weight $d+1-v$ and the weight $v$ in \eqref{eq:support-budget} add to $d+1$ for every $E_v$. This lets us count the exponents of the error variables and the remaining derivatives together. Write $\mathbf e=(e_0,\ldots,e_{h-1})$, $\mathbf c=(c_h,\ldots,c_d)$ and $|\mathbf e|=\sum_{v=0}^{h-1}e_v$.

\begin{lemma}\label{lem:joint}
At one point and one prefix length $h$, the number of nontrivial linear conditions in \eqref{eq:local-conditions} is at most the number $N_h(W)$ of tuples $(l,\mathbf e,\mathbf c)\in\NN^{d+2}$ satisfying
\begin{equation}\label{eq:Nh-bound}
 l+(d+1)|\mathbf e|+\sum_{j=h}^d jc_j\le W+mh-1.
\end{equation}
\end{lemma}
\begin{proof}
For any index giving a nontrivial condition in \eqref{eq:local-conditions}, put
\[
 l=mh-1-a-\sum_{v=0}^{h-1}(d+1-v)e_v\ge0.
\]
Substituting for $a$ in \eqref{eq:support-budget} gives \eqref{eq:Nh-bound}. The tuple determines $a$, so different powers of $T$ are counted separately even when $\mathbf e,\mathbf c$ are the same. We obtain an upper bound by dropping the additional restriction $l+\sum_{v=0}^{h-1}(d+1-v)e_v\le mh-1$ imposed by $a\ge0$.
\end{proof}

Put $M=m(1+\eta)$, $B=\lceil M\rceil$ and $x_+=\max\{x,0\}$. Write $w(\mathbf b)=\sum_{i=1}^d i b_i$. To count the available coefficients, define
\begin{equation}\label{eq:Fcount}
 F(W)=\frac12\sum_{\mathbf b\in\Lambda_d(W)}
                     (M-|\mathbf b|)_+^2 .
\end{equation}
For fixed $\mathbf b\in\Lambda_d(W)$, the remaining exponents satisfy $a+tb_0<t(M-|\mathbf b|)$. With $x=M-|\mathbf b|$, the number of pairs $(a,b_0)$ is at least
\[
 t\sum_{b_0\ge0}(x-b_0)_+\ \ge\
 t\int_0^\infty(x-y)_+\,dy=\frac t2 x_+^2.
\]
Hence $|\mathcal M|\ge tF(W)$. Since $t\ge rsR_0$ and there are $r$ points, a sufficient condition for a nonzero solution is
\begin{equation}\label{eq:finite-count}
 \sum_{h=1}^sN_h(W)<sR_0 F(W).
\end{equation}

We need only one $W$ for which \eqref{eq:finite-count} holds. Summing both sides with weights $z^W$ lets us cancel the factors arising from the variables $Y_h,\ldots,Y_d$. For $0<z<1$, put
\[
 P(z)=\prod_{i=1}^d(1-z^i)^{-1},\qquad
 \mu(z)=\sum_{i=1}^d\frac{z^i}{1-z^i}.
\]

\begin{lemma}\label{lem:series}
For every $0<z<1$ and $1\le h\le s$,
\begin{align}
 \sum_{W\ge1}z^W F(W)
 &\ge \frac{zP(z)}{2(1-z)}(M-\mu(z))_+^2,\label{eq:gf-free}\\
 \sum_{W\ge1}z^W N_h(W)
 &\le \frac{z^{1-mh}P(z)}{(1-z)^2}
       \frac{\prod_{j=1}^{h-1}(1-z^j)}{(1-z^{d+1})^h}.
       \label{eq:gf-conditions}
\end{align}
An empty product equals one.
\end{lemma}
\begin{proof}
For each $\mathbf b\in\NN^d$, summation over $W\ge\max\{1,w(\mathbf b)\}$ gives the factor $z^{\max\{1,w(\mathbf b)\}}/(1-z)$, which is at least $z^{1+w(\mathbf b)}/(1-z)$. The numbers $z^{w(\mathbf b)}/P(z)$ form a probability distribution on $\NN^d$. Its coordinates are independent, with $\Pr(b_i=k)=(1-z^i)z^{ik}$, so the mean of $|\mathbf b|$ is $\mu(z)$. Writing $\mathbb E$ for expectation under this distribution, we obtain
\[
 \sum_{W\ge1}z^W F(W)\ge
 \frac{zP(z)}{2(1-z)}\,\mathbb E\bigl[(M-|\mathbf b|)_+^2\bigr].
\]
Jensen's inequality for $x\mapsto(M-x)_+^2$ now gives \eqref{eq:gf-free}.

Let $A_h(v)$ count the tuples in \eqref{eq:Nh-bound} with the right-hand side replaced by $v$. Summing geometric series gives
\[
 \sum_{v\ge0} A_h(v)z^v
 =\frac{\prod_{j=h}^d(1-z^j)^{-1}}
 {(1-z)^2(1-z^{d+1})^h}.
\]
One factor $(1-z)^{-1}$ counts $l$ and the other counts the unused part of $v$. Since $N_h(W)=A_h(W+mh-1)$, we have
\[
 \sum_{W\ge1} z^W N_h(W)
 =z^{1-mh}\sum_{v\ge mh}A_h(v)z^v .
\]
Extending the last sum to $v\ge0$ proves \eqref{eq:gf-conditions}. All series converge absolutely for $0<z<1$.
\end{proof}

\subsection{Existence of an interpolant}
To compare the two series, take $z=d/(d+1)$. The mean $\mu(z)$ is then at most $dH_d$, where $H_d=\sum_{i=1}^d1/i$. Define
\begin{equation}\label{eq:delta-theta}
 \Delta=\frac{M}{d}-H_d,\qquad
 \theta=\frac{\exp(m/d)}{d(1-\exp(-1))}.
\end{equation}

\begin{lemma}\label{lem:finite-test}
Suppose $\Delta>0$ and
\begin{equation}\label{eq:d-choice}
 2(1+1/d)\sum_{h=1}^s(h-1)!\,\theta^h<sR_0\Delta^2 .
\end{equation}
Then some integer $1\le W\le dB$ satisfies \eqref{eq:finite-count}.
\end{lemma}
\begin{proof}
Since $z^{-i}=(1+1/d)^i\ge1+i/d$, we have $\mu(z)\le dH_d$ and $M-\mu(z)\ge d\Delta>0$. Dividing \eqref{eq:gf-conditions} by the lower bound in \eqref{eq:gf-free} cancels $P(z)$ and gives
\begin{align*}
 \frac{\sum_{W\ge1} z^W N_h(W)}{\sum_{W\ge1}z^W F(W)}
 &\le \frac{2(d+1)}{d^2\Delta^2}
       \frac{z^{-mh}\prod_{j=1}^{h-1}(1-z^j)}{(1-z^{d+1})^h}\\
 &\le \frac{2(1+1/d)}{\Delta^2}(h-1)!\,\theta^h .
\end{align*}
Here $z^{-mh}\le\exp(mh/d)$, $1-z^j\le j/d$ and $z^{d+1}<\exp(-1)$. Summing over $h$ and applying \eqref{eq:d-choice} proves \eqref{eq:finite-count} for at least one $W\ge1$, since otherwise the reverse weak inequality would hold for the sums over $W$.

Every nonzero summand of \eqref{eq:Fcount} has $|\mathbf b|<M$ and $w(\mathbf b)\le d|\mathbf b|\le dB$. Thus $F(W)$ is constant for $W\ge dB$, while each $N_h(W)$ is nondecreasing. If any larger $W$ works, $dB$ works as well.
\end{proof}

The factor $\exp(m/d)/d$ in $\theta$ suggests taking $m=Kd$ and $d$ proportional to $s\exp(K)$. Then the sum in \eqref{eq:d-choice} is small, and the difference between $K(1+\eta)$ and $H_d$ can be controlled by choosing $K$.

\begin{proposition}\label{prop:interpolation}
Fix $s\ge1$, $0<R_0\le1$ and $\eta>0$. Choose positive integers $K,d,m$ satisfying
\begin{equation}\label{eq:order-choice}
 \begin{gathered}
 K\eta\ge1+\log(8s)+\frac{3}{s\sqrt{R_0}},\\
 4s\exp(K)\le d\le8s\exp(K),\qquad m=Kd .
 \end{gathered}
\end{equation}
Here $\log$ denotes the natural logarithm. Some integer $1\le W\le dB$ satisfies \eqref{eq:finite-count}. For any such $W$, every HRS code of rate $t/(rs)\ge R_0$ over any finite field and every received matrix $\recv$ admit a nonzero $Q$ supported on $\mathcal M$ satisfying \eqref{eq:local-conditions} at every point and prefix length. For fixed parameters such a $Q$ can be found in polynomial time in $n$ and $\log q$.
\end{proposition}
\begin{proof}
We have $\theta\le1/(4s(1-\exp(-1)))<1/(2s)$. The ratio of consecutive terms of the sum in \eqref{eq:d-choice} is $h\theta<1/2$ for $h<s$, so the sum is at most $2\theta<1/s$. Also
\[
 \Delta\ge K(1+\eta)-1-\log d
 \ge K\eta-1-\log(8s)\ge\frac{3}{s\sqrt{R_0}} .
\]
Thus the left side of \eqref{eq:d-choice} is less than $4/s$ and the right side is at least $9/s$. Lemma~\ref{lem:finite-test} gives a $W$ satisfying \eqref{eq:finite-count}. By Lemma~\ref{lem:joint} the rank of the system is at most $r\sum_hN_h(W)<rsR_0F(W)\le|\mathcal M|$. This proves existence.

The choice of $W$ requires only rational arithmetic. For \eqref{eq:Fcount}, count vectors by the pair $(w(\mathbf b),|\mathbf b|)$ up to $(dB,B)$. Starting with one empty vector at $(0,0)$, process the coordinates in order, adding $(ik,k)$ for each possible value $b_i=k$. For \eqref{eq:Nh-bound} use the same procedure with a single weight up to $dB+ms\le2dB$. Cumulative sums give the two sides of \eqref{eq:finite-count} for every $1\le W\le dB$. The integer counts are at most $(2dB+1)^{d+2}$, and if $M$ has denominator $b$, then $2b^2F(W)$ is an integer. Thus the search takes time polynomial in $d,B$ and the bit lengths of $R_0,\eta$.

For fixed parameters there are $O(t)$ unknowns and $O(r)$ nontrivial conditions. Expand each interpolation monomial under \eqref{eq:inverse} with $X=\alpha+T$ modulo $T^{mh}$ and solve the resulting homogeneous system by Gaussian elimination.
\end{proof}

Each candidate determines its own prefix lengths. Summing their contributions over the distinct evaluation points gives a single differential equation common to all candidates.

\begin{corollary}\label{cor:vanishing}
Let $Q\ne0$ be supported on $\mathcal M$ in \eqref{eq:monomial-space} and satisfy \eqref{eq:local-conditions} at every evaluation point and for every prefix length $1\le h\le s$. If $\agr(f,\recv)\ge A_*=(1+\eta)t$ and $\deg f<t$, then
\begin{equation}\label{eq:global-equation}
 Q(X,f,\hder{1}f,\ldots,\hder{d}f)\equiv0.
\end{equation}
\end{corollary}
\begin{proof}
For each point with $\mu_j(f,\recv)>0$, Lemma~\ref{lem:local}, applied with $h=\mu_j(f,\recv)$, gives a zero of multiplicity at least $m\mu_j(f,\recv)$. The points are distinct. The polynomial in \eqref{eq:global-equation} has at least $m\agr(f,\recv)\ge mA_*$ zeros counted with multiplicity, whereas its degree is strictly less than $mA_*$ by \eqref{eq:degree-after-evaluation}. It must be zero.
\end{proof}

\section{Symbolic Reconstruction and Decoding for Fixed Multiplicity}\label{sec:decoding}
Corollary~\ref{cor:vanishing} reduces the search to polynomial solutions of \eqref{eq:global-equation}. There may be too many to enumerate. To prove Theorem~\ref{thm:fixed-intro}, we cover the solutions by polynomial families and use linear algebra to select possible mismatch sets without assigning values to the parameters. The selection may retain sets that no solution realizes. When the proposed prefixes have total length at least $t$, Hermite interpolation gives at most one candidate. We test each candidate against both the differential equation and the distance bound.

\subsection{A polynomial family of Taylor expansions}
We use the Taylor recursion of Kopparty \cite{kop} and the symbolic viewpoint of HKS \cite[Lemma~6.6 and Appendix~C]{hks}. For the subsequent linear algebra we need polynomial dependence on the parameters. We therefore give the inverse of the leading partial derivative its own parameter. We also keep the center of expansion as an indeterminate. This avoids any search for a regular point over the base field.

Let $0\le d<t\le p$, $1\le B<p$ and $D\ge0$. Given a nonzero $Q\in\F_q[X,Y_0,\ldots,Y_d]$ with
\[
 \deg_X Q\le D,\qquad \deg_{Y_0,\ldots,Y_d}Q\le B,
\]
we consider the identity
\begin{equation}\label{eq:ode}
 Q(X,f,\hder{1}f,\ldots,\hder{d}f)=0
 \quad\text{in }\F_q[X],\qquad \deg f<t.
\end{equation}
We take $d,B,D$ to be integers. The degree bound $D$ here concerns $X$ alone. Write $F_{Y_i}$ for an ordinary formal partial derivative. We continue to use $\hder{i}$ for Hasse derivatives in $X$.

The partial derivative with respect to the highest variable of $Q$ may vanish identically along a solution. We first show how to choose a derivative of $Q$ that gives a recursion along that solution.

\begin{lemma}\label{lem:regular}
Let $\mathcal D(Q)$ consist of all nonzero ordinary mixed partial derivatives of $Q$ in $Y_0,\ldots,Y_d$, including $Q$ itself. For every solution $f$ of \eqref{eq:ode} there is an $F\in\mathcal D(Q)$ depending on at least one $Y_i$ such that, for the largest such index $h$,
\begin{align*}
 F(X,f,\ldots,\hder{h}f)&=0,\\
 G(X):=F_{Y_h}(X,f,\ldots,\hder{h}f)&\ne0 .
\end{align*}
\end{lemma}
\begin{proof}
Choose $F$ of minimum total $Y$-degree among the members vanishing identically on $f$ and its derivatives. The set is nonempty since it contains $Q$. A nonzero polynomial in $X$ alone cannot vanish identically after this substitution. Thus $h$ exists. Since $F$ depends on $Y_h$ and its degree in $Y_h$ is less than $p$, $F_{Y_h}$ is a nonzero member of $\mathcal D(Q)$ of smaller total $Y$-degree. The minimality of $F$ gives the second assertion.
\end{proof}

For each $F$ depending on some $Y_i$, introduce $h+3$ independent parameters
\[
 \mathbf z=(U,b_0,\ldots,b_h,z).
\]
Here $U$ is the center, $b_i$ represents $\hder{i}f(U)$ and $z$ represents the inverse of $G(U)$. We do all computations in $\F_q[\mathbf z]$. Put $a_i=b_i$ for $0\le i\le h$. For $1\le k<t-h$, set
\begin{align}
 V_{i,k}(T)&=\sum_{\substack{0\le j\le k\\i+j<h+k}}
        \binom{i+j}{i}a_{i+j}T^j,\qquad 0\le i\le h,\label{eq:trunc}\\
 a_{h+k}&=-z\binom{h+k}{h}^{-1}
      [T^k]F(U+T,V_{0,k},\ldots,V_{h,k}).\label{eq:recurrence}
\end{align}
Since $h+k<t\le p$, the scalar inverse in \eqref{eq:recurrence} exists. The resulting polynomial family is
\begin{equation}\label{eq:family}
 \Phi_F(X,\mathbf z)=\sum_{i=0}^{t-1}a_i(X-U)^i.
\end{equation}
If $h=t-1$, the initial coefficients already give the entire sum.

\begin{lemma}\label{lem:coverage}
Every solution of \eqref{eq:ode} is a specialization of some $\Phi_F$, with parameter values in an extension field of $\F_q$.
\end{lemma}
\begin{proof}
Choose $F$ by Lemma~\ref{lem:regular}. Work for this proof in the rational function field $\F_q(u)$, with $u$ transcendental. The nonzero polynomial $G$ satisfies $G(u)\ne0$. Set
\[
 U=u,\qquad b_i=\hder{i}f(u)\quad(0\le i\le h),\qquad z=G(u)^{-1}.
\]
We prove inductively that $a_i$ specializes to $\hder{i}f(u)$ for every $i<t$. This holds for $i\le h$. At the next step write $c=\hder{h+k}f(u)$. By \eqref{eq:composition}, the expansion of $\hder{i}f(u+T)$ modulo $T^{k+1}$ is the specialized $V_{i,k}$ for $i<h$. For $i=h$ it is
\[
 V_{h,k}(T)+\binom{h+k}{h}cT^k .
\]
In the coefficient of $T^k$ of the substituted $F$, the new term can be used only once, since $2k\ge k+1$. All other factors in that contribution are evaluated at $T=0$. Hence
\[
 0=[T^k]F(u+T,V_{0,k},\ldots,V_{h,k})
         +\binom{h+k}{h}G(u)c.
\]
Solving for $c$ gives \eqref{eq:recurrence}. The Taylor expansion at $u$ now gives \eqref{eq:family} equal to $f$. No computation in $\F_q(u)$ is needed by the algorithm.
\end{proof}

The recurrence allows arbitrary values of $\mathbf z$, so the families can contain polynomials that fail \eqref{eq:ode}. We will test the original equation after recovering a candidate. We next bound the size of the symbolic calculation. A bound obtained by multiplying the current degree by $B$ at each step would be exponential. The coefficient of $T^k$ only involves products whose orders in $T$ sum to $k$.

\begin{lemma}\label{lem:degree}
Let $C=D+B$ and $L=(2C+1)t$. For every family $\Phi_F$ in \eqref{eq:family}, the total degrees in $\mathbf z$ satisfy
\begin{equation}\label{eq:parameter-degree}
 \begin{gathered}
 \deg_{\mathbf z}\Phi_F\le L,\narrowbreak
 \quad \deg_{\mathbf z}a_{h+k}\le 2Ck-C+1\quad(1\le k<t-h).
 \end{gathered}
\end{equation}
For fixed $d,B$ all the families can be constructed deterministically in $\operatorname{poly}_{d,B}(t,D+1,\log q)$ bit operations.
\end{lemma}
\begin{proof}
If $h=t-1$, each summand $b_i(X-U)^i$ in \eqref{eq:family} has parameter degree $i+1\le t$, so $\deg_{\mathbf z}\Phi_F\le t\le L$ and there are no recursive coefficients to bound.

Suppose $h<t-1$ and fix $1\le k<t-h$. Consider a contribution to $[T^k]$ from a monomial $X^a\prod_{i=0}^h Y_i^{r_i}$ of $F$. Thus $a\le D$ and $\sum_i r_i\le B$. Among the factors selected from the $V_{i,k}$, let
\[
 a_{h+v_1},\ldots,a_{h+v_b}\qquad(v_j>0)
\]
be those with index greater than $h$, counted with repetition. Each $v_j\le k-1$ by \eqref{eq:trunc}. An occurrence of $a_{h+v_j}$ in $V_{i,k}$ carries $T^{h+v_j-i}$, with $h+v_j-i\ge v_j$. Hence $\sum_jv_j\le k$.

The factors from $(U+T)^a$ and the initial coefficients have total parameter degree at most $a+\sum_i r_i-b\le C-b$. Including the factor $z$ in \eqref{eq:recurrence}, induction bounds the degree of this contribution by
\begin{equation}\label{eq:induction}
 1+C-b+\sum_{j=1}^b(2Cv_j-C+1)
 =1+C+2C\sum_{j=1}^b v_j-Cb .
\end{equation}
If $b=0$, this is $1+C\le2Ck-C+1$, which also proves the base case $k=1$. If $b=1$, use $v_1\le k-1$ to obtain at most $1+2C(k-1)$. If $b\ge2$, use $\sum_jv_j\le k$ and subtract at least $2C$ in \eqref{eq:induction}. All three bounds are at most $2Ck-C+1$. The sum over monomials satisfies the same bound. In \eqref{eq:family}, $(X-U)^i$ adds at most $i\le t-1$ to the parameter degree, so $\deg_{\mathbf z}\Phi_F\le L$.

There are at most $(B+1)^{d+1}$ derivatives to consider. For each monomial of $F$ we multiply the factors modulo $T^{k+1}$. Before coefficient extraction, any partial product has parameter degree at most $D+BL$, since it has at most $B$ factors from the $V_{i,k}$. It therefore needs at most
\[
 (k+1)\binom{D+BL+h+3}{h+3}
\]
field elements in dense representation. The number of monomials of $F$ is at most $(D+1)\binom{B+d+1}{d+1}$. Binomial coefficients can be computed by Pascal's identity, even if $D\ge p$. These bounds, together with $h\le d$, give the stated cost.
\end{proof}

\subsection{Finding the possible sets of mismatches}
For a fixed family, each entry of the received matrix gives a polynomial in $\mathbf z$. Its zero set describes a match. We need the set of nonzero entries at an unknown parameter value. The proof of the zero-pattern bound of R\'onyai, Babai and Ganapathy \cite[Section~3]{rbg} attaches a product to each such set. We use this product to select a basis after each new entry. The resulting list may include sets that no parameter value realizes.

\begin{lemma}\label{lem:patterns}
Let $n,\nu\ge1$, $L\ge0$ be integers and let $P_1,\ldots,P_n\in\F_q[Z_1,\ldots,Z_\nu]$ have degree at most $L$, and put
\[
 M=\binom{nL+\nu}{\nu}.
\]
One can deterministically produce a collection of at most $M$ subsets of $\{1,\ldots,n\}$ containing the set
\[
 \{i:P_i(\mathbf w)\ne0\}
\]
for every $\mathbf w\in K^\nu$ over every extension field $K$ of $\F_q$. For fixed $\nu\ge1$ the algorithm uses $O(nM^3)$ field operations and a number of bit operations polynomial in $n,M,\log q$.
\end{lemma}
\begin{proof}
Label $S$ by the formal polynomial $P_S=\prod_{i\in S}P_i$, with $P_\varnothing=1$. Start with $\mathcal C_0=\{\varnothing\}$. At step $k$, for each $S\in\mathcal C_{k-1}$ generate
\[
  S\ \text{with label }P_S,\qquad
  S\cup\{k\}\ \text{with label }P_SP_k .
\]
Order the new sets by \emph{nonincreasing cardinality}, breaking ties lexicographically by their increasing lists of indices. Start with an empty basis at this step. Include a set in $\mathcal C_k$ if and only if the coefficient vector of its label is independent of the vectors already selected at step $k$. Store the original labels for the next step. Row operations are performed on a separate copy for the independence tests.

Fix $K$ and $\mathbf w$. We prove by induction that
\[
 S_k=\{i\le k:P_i(\mathbf w)\ne0\}\in\mathcal C_k .
\]
This is true at $k=0$. By induction $S_{k-1}$ is retained, so $S_k$ is generated. Every set $T$ processed before $S_k$ is distinct from $S_k$ and has $|T|\ge|S_k|$. It contains an index outside $S_k$, whence
\[
 P_T(\mathbf w)=0,\qquad P_{S_k}(\mathbf w)\ne0.
\]
Thus $P_{S_k}$ cannot lie in the $\F_q$-span of the earlier labels. Indeed, applying evaluation at $\mathbf w$ to such a relation would contradict the displayed inequalities. This proves the induction for all extension fields at once.

The labels have degree at most $nL$ and hence coefficient vectors of length $M$. At most $M$ labels survive each step, so at most $2M$ are considered at the next step. Dense multiplication and incremental elimination cost $O(M^3)$ field operations per step. Indexing monomials, sorting sets and copying their original labels require polynomial time in $n,M,\log q$ for fixed $\nu$. All polynomials are kept as formal coefficient arrays. Reducing them modulo $Z_i^q-Z_i$ would invalidate evaluation over extension fields.
\end{proof}

The order of selection matters. For $P_1=1$, both the empty set and $\{1\}$ have label $1$. Processing the empty set first would discard the only realizable set. Conversely, for $P_1=P_2=Z_1$ the final basis has labels $Z_1^2,Z_1,1$. The singleton attached to $Z_1$ cannot occur. The next step handles these extra sets without testing whether they are realizable.

\subsection{Recovering the message from the prefixes}
The preceding lemma gives an algebraic description of the errors using individual entries. The NRT metric now enters through the location of the first mismatch in each column.

\begin{theorem}\label{thm:recovery}
Let $0\le d<t\le p$, $1\le B<p$ and $0\le e\le n-t$ be integers. Suppose $0\ne Q\in\F_q[X,Y_0,\ldots,Y_d]$ has $X$-degree at most $D$ and total $Y$-degree at most $B$. All solutions $f\in\F_q[X]_{<t}$ of \eqref{eq:ode} with $\dn(\recv,\EV(f))\le e$ can be found deterministically in
\[
 \operatorname{poly}_{d,B}(n,D+1,\log q)
\]
bit operations for fixed $d,B$. Their number is at most
\begin{equation}\label{eq:recovery-list}
 (B+1)^{d+1}\binom{nL+d+3}{d+3},\qquad L=(2(D+B)+1)t.
\end{equation}
\end{theorem}
\begin{proof}
For each $\Phi_F$ form the following $n$ polynomials in order of increasing column $1\le j\le r$ and, within each column, increasing derivative order $0\le i<s$.
\begin{equation}\label{eq:mismatches}
 P_{i,j}(\mathbf z)=
 \left.\partial_X^{(i)}\Phi_F(X,\mathbf z)\right|_{X=\alpha_j}-y_{i+1,j}.
\end{equation}
Here $\partial_X^{(i)}$ treats the parameters as constants. This operation and the evaluation at $\alpha_j$ do not increase their degree, which is bounded by $L$ by Lemma~\ref{lem:degree}.

Apply Lemma~\ref{lem:patterns} with $\nu=h+3$. For each retained set $S$ of pairs $(i,j)$, put
\[
 \mu_j(S)=\min\bigl(\{i:(i,j)\in S\}\cup\{s\}\bigr).
\]
Discard $S$ if $\sum_j\mu_j(S)<n-e$. For each remaining $S$, solve the linear system
\begin{equation}\label{eq:prefix-system}
 \sum_{v=i}^{t-1}\binom vi f_v\alpha_j^{v-i}=y_{i+1,j},
 \qquad 0\le i<\mu_j(S),\quad 1\le j\le r
\end{equation}
over $\F_q$ for the coefficients of $f=\sum_{v=0}^{t-1}f_vX^v$. If $i\ge t$ the sum is empty and still imposes a consistency check. The difference of any two solutions would be divisible by $\prod_j(X-\alpha_j)^{\mu_j(S)}$, of degree at least $n-e\ge t$. Hence each system has at most one solution. Discard inconsistent systems and remove repeated candidates.

Every solution $f$ of \eqref{eq:prefix-system} satisfies $\mu_j(f,\recv)\ge\mu_j(S)$ for each $j$, even if $S$ is unrealizable. Thus
\[
 \dn(\recv,\EV(f))\le n-\sum_j\mu_j(S)\le e .
\]
For a general $Q$, such an $f$ may still fail to satisfy \eqref{eq:ode}. We retain both the equation and distance tests for clarity.

Every desired $f$ is a specialization of some $\Phi_F$ by Lemma~\ref{lem:coverage}. Its actual mismatch set survives by Lemma~\ref{lem:patterns}, including when the specializing tuple lies in $\F_q(u)^{h+3}$. Its true correct prefixes have total length at least $n-e$, and \eqref{eq:prefix-system} recovers $f$ uniquely. Conversely, every polynomial returned passes both tests. This proves correctness even when a retained set is unrealizable.

There are at most $(B+1)^{d+1}$ families, each with at most $\binom{nL+d+3}{d+3}$ retained sets. This proves \eqref{eq:recovery-list}. For fixed $d,B$, Lemmas~\ref{lem:degree} and~\ref{lem:patterns} give polynomial cost for the construction and selection. Each system has at most $n$ rows and $t$ unknowns. The identity test amounts to comparing the coefficients of a univariate polynomial of degree at most $D+B(t-1)$ with zero. All tests and the removal of duplicates take polynomial time in the stated parameters.
\end{proof}

We illustrate both tests on a nonlinear equation. This example concerns the intersection of the solution set of a given equation with a ball. In the decoding algorithm below, interpolation ensures that every message in the decoding ball satisfies the equation.

\begin{example}\label{ex:nonlinear}
Let $q=5$, $s=2$, $t=3$, $\pts=(0,1,3)$ and $e=3$. Take
\[
 \recv=\begin{pmatrix}0&0&4\\0&0&0\end{pmatrix},
 \qquad Q=Y_1^2-4Y_0.
\]
For $F=Q$, \eqref{eq:recurrence} gives $a_2=2zb_1$ and
\[
 \Phi_F=b_0+b_1(X-U)+2zb_1(X-U)^2 .
\]
Along the zero solution, $Q_{Y_1}$ vanishes identically, so the specialization $z=G(U)^{-1}$ in Lemma~\ref{lem:coverage} is unavailable for $F=Q$. The formal family for $Q$ still contains zero when $b_0=b_1=0$. The derivative $F=2Y_1$ has $F_{Y_1}=2$ and gives the second family $b_0+b_1(X-U)$. All other nonzero derivatives are constants.

For instance, take $f=X^2$. Its first column is correct, its second column fails at order zero and its third column fails at order one. The resulting prefixes give $f(0)=\hder{1}f(0)=0$ and $f(3)=4$, determining $X^2$. The messages passing both tests are
\[
\begin{array}{c|c|c}
 f & (\mu_1,\mu_2,\mu_3) & \dn(\recv,\EV(f))\\ \hline
 0 &(2,2,0)&2\\
 X^2 &(2,0,1)&3\\
 (X-1)^2 &(0,2,1)&3
\end{array}
\]
Indeed, for $f=a+bX+cX^2$ the equation requires $b^2=4a$ and $b(c-1)=c(c-1)=0$. Its solutions are $0$ and $(X-v)^2$ for $v\in\F_5$. If $v\notin\{0,1\}$, then $(X-v)^2$ fails at order zero in both of the first two columns, so its distance is at least $4>e$. The polynomial $X-X^2$ has prefix lengths $(1,1,2)$ and distance $2$ from $\recv$, but fails the original equation.
\end{example}

\subsection{Decoding without a lower bound on the rate}
We divide the available agreement margin $\varepsilon n$ between two uses. One part increases the dimension for interpolation and keeps the total $Y$-degree bounded even when $t/n$ tends to zero. We express the rest relative to the enlarged dimension. This gives a larger relative margin at low rates.

Set $\delta=\min\{\varepsilon,1/2\}$ and put
\begin{equation}\label{eq:pad}
 \begin{gathered}
 u=t+\lfloor\delta\varepsilon n\rfloor,\qquad
 \rho=u/n,\qquad R_0=\rho,\\
 \eta=\frac{(1-\delta)\varepsilon}{\rho},\qquad
 e=\lfloor n-t-\varepsilon n\rfloor .
 \end{gathered}
\end{equation}
Since $1\le t\le(1-\varepsilon)n$, we have $\delta\varepsilon<\rho\le1$ and
\begin{equation}\label{eq:pad-agreement}
 (1+\eta)u=u+(1-\delta)\varepsilon n
 \le t+\varepsilon n\le n-e .
\end{equation}
Thus every desired message satisfies the agreement requirement at dimension $u$. We use the original dimension $t$ for reconstruction.

We can choose $d$ and $m$ independently of the rate. One explicit choice is
\begin{equation}\label{eq:explicit-parameters}
 \begin{gathered}
 K=\left\lceil\frac{1+H_{8s}+3/s}{(1-\delta)\varepsilon}\right\rceil,\\
 d=\left\lceil 7s(1+1/K)^{K^2}\right\rceil,\qquad m=Kd .
 \end{gathered}
\end{equation}
Indeed, $H_{8s}\ge\log(8s)$ and $\rho\le1$ give
\[
 K\eta\ge\frac{1+\log(8s)+3/s}{\rho}
 \ge 1+\log(8s)+\frac{3}{s\sqrt{\rho}} .
\]
Using $x-x^2/2\le\log(1+x)\le x$ for $x\ge0$ gives $K-1/2\le K^2\log(1+1/K)\le K$. Since $7\exp(-1/2)>4$, rounding up in \eqref{eq:explicit-parameters} gives $4s\exp(K)\le d\le8s\exp(K)$. This verifies \eqref{eq:order-choice} using parameters computable by rational arithmetic.

The value $B=\lceil m(1+\eta)\rceil$ and the choice of $W$ may depend on the rate. Since $\rho>\delta\varepsilon$, we have $1+\eta<1/\delta$. It follows that
\begin{equation}\label{eq:parameter-size}
 \begin{gathered}
 d\le m\le B\le\lceil m/\delta\rceil,\qquad W\le dB,\\
 B=\exp\!\bigl(O(\log(2s)/\varepsilon)\bigr).
 \end{gathered}
\end{equation}
Here we used $H_{8s}\le1+\log(8s)$, so $K=O(\log(2s)/\varepsilon)$. In particular, for fixed $s$ we have $\log d=O_s(1/\varepsilon)$.

\begin{algobox}{List decoding at fixed multiplicity}\label{alg:fixed}
\textbf{Parameters.} Fix $s\ge1$ and $0<\varepsilon<1$. Choose $d,m$ by \eqref{eq:explicit-parameters}.\\
\textbf{Input.} $\pts,t,\recv$ as in Theorem~\ref{thm:fixed-intro}.\\
\textbf{Output.} All messages of degree less than $t$ within NRT distance $e$ in \eqref{eq:pad}.
\begin{enumerate}
\item Compute \eqref{eq:pad} and $B=\lceil m(1+\eta)\rceil$. If $t\le B$, run Algorithm~\ref{alg:prune} on $\F_q[X]_{<t}$ with basis $1,X,\ldots,X^{t-1}$ at radius $e$ and return its output.
\item Choose the least $1\le W\le dB$ satisfying \eqref{eq:finite-count}. In Section~\ref{sec:interpolation} replace $t$ by $u$. Construct a nonzero $Q$ supported on \eqref{eq:monomial-space} by imposing \eqref{eq:local-conditions} at every point and prefix length.
\item For each $F\in\mathcal D(Q)$ depending on some $Y_i$, form $\Phi_F$ by \eqref{eq:trunc}--\eqref{eq:family} using $t$ coefficients. Apply Lemma~\ref{lem:patterns} to \eqref{eq:mismatches}.
\item For each retained set with $\sum_j\mu_j(S)\ge n-e$, solve \eqref{eq:prefix-system}. Collect the distinct solutions of the consistent systems.
\item Return precisely those candidates $f$ that satisfy \eqref{eq:ode} and $\dn(\recv,\EV(f))\le e$.
\end{enumerate}
\end{algobox}

\begin{proof}[Proof of Theorem~\ref{thm:fixed-intro}]
If $t\le B$, Lemma~\ref{lem:affine-pruning} applies since $e\le n-t$. This branch takes $n^{B+O(1)}\operatorname{poly}(\log q)$ bit operations and returns at most $\binom nt\le n^B$ messages.

Otherwise $d\le B<t\le p$. Proposition~\ref{prop:interpolation} at dimension $u$ ensures that Step~2 succeeds. By \eqref{eq:pad-agreement} and Corollary~\ref{cor:vanishing}, every message in the target ball satisfies \eqref{eq:ode}. The monomial restriction \eqref{eq:monomial-space} at dimension $u$ gives total $Y$-degree less than $m(1+\eta)$ and $\deg_X Q<Bu$. Apply Theorem~\ref{thm:recovery} with $D=Bu$ and the original $t$. There is no need for $p\ge u$.

We give the dependence on $d$ explicitly. Here $s\le d\le m\le B<t\le n$, so $D,ms,dB\le n^2$. The numbers $R_0,\eta$ in \eqref{eq:pad} use $O(\log n)$ bits for fixed rational $\varepsilon$, so the search for $W$ in Proposition~\ref{prop:interpolation} takes polynomial time in $n$. The interpolation matrix has at most $(D+1)(B+1)^{d+1}$ columns. For each pair $(\alpha,h)$, expansion modulo $T^{mh}$ preserves the bound $B$ on the total degree in the $d+1$ variables $E_0,\ldots,E_{h-1},Y_h,\ldots,Y_d$. Thus at most $ms(B+1)^{d+1}$ coefficients per column are needed for that pair, even for partial products. There are $rs=n$ pairs. Successive multiplication and elimination take $n^{O(d)}$ field operations.

For reconstruction, $L=(2(D+B)+1)t=O(n^3)$ and there are at most $(B+1)^{d+1}$ families. With $\nu$ parameters per family, the arrays for a truncated product in Lemma~\ref{lem:degree} and a label in Lemma~\ref{lem:patterns} have sizes at most
\begin{equation}\label{eq:array-sizes}
 t\binom{D+BL+\nu}{\nu}
 \quad\text{and}\quad
 \binom{nL+\nu}{\nu},
\end{equation}
respectively. Both are $n^{O(\nu)}$ since $\binom{a+\nu}{\nu}\le(a+1)^\nu$ for $a\ge0$. Using exponent vectors to index coefficients, dense multiplication, basis selection and the handling of sets take time polynomial in these sizes, $n,\nu,\log q$ and the number of interpolation monomials, with polynomial degrees independent of $d,B$ and $\nu$. Indeed, multiplication can loop over pairs of coefficients, and each selection step considers at most $2\binom{nL+\nu}{\nu}$ labels. The prefix systems, identity and distance tests, and removal of duplicates also have polynomial cost in these quantities and the number of families. Since $\nu\le d+3$, the total bit cost in this branch is $n^{O(d)}\operatorname{poly}(\log q)$, and \eqref{eq:recovery-list} gives at most $n^{O(d)}$ messages.

Finally, computing \eqref{eq:explicit-parameters} takes time polynomial in $s,K$ and the encoding length of the fixed $\varepsilon$, by taking a common denominator for $H_{8s}$ and raising integers to the power $K^2$. Combining both branches with \eqref{eq:parameter-size} proves the theorem.
\end{proof}

\subsection{Specialization to Reed--Solomon codes}\label{subsec:rs}
When $s=1$, $\HRS_t(\pts,1)=\RS_t(\pts)$ and NRT agreement is Hamming agreement. The only nonempty prefix has length $h=1$. In this case \eqref{eq:E-coordinates} and \eqref{eq:inverse} read
\begin{align*}
 E_0&=Y_0-y_0+\sum_{j=1}^d(-T)^jY_j,\\
 Y_0&=y_0+E_0+\sum_{j=1}^d(-1)^{j+1}T^jY_j .
\end{align*}
Condition~\eqref{eq:local-conditions} sets to zero the coefficients of $T^aE_0^b\prod_{j=1}^dY_j^{c_j}$ for $a+(d+1)b<m$. This is the hidden-derivative interpolation condition of BCPZZ and HKS \cite{bcpzz,hks}. The prefix system \eqref{eq:prefix-system} reduces to ordinary interpolation at matching positions.

\begin{corollary}\label{cor:rs}
Fix $0<\varepsilon<1$. For a Reed--Solomon code of length $r$ with $1\le t\le(1-\varepsilon)r$ and $p\ge t$, all messages within Hamming distance $\lfloor r-t-\varepsilon r\rfloor$ of a received word can be found deterministically in $r^{\exp(O(1/\varepsilon))}\operatorname{poly}(\log q)$ bit operations. The list size is at most $r^{\exp(O(1/\varepsilon))}$.
\end{corollary}

For comparison, BCPZZ \cite[Corollary~5.1]{bcpzz} allow the actual rate $R=t/r$ to lie below a prescribed upper bound $R'$. For every $0<R\le1-\varepsilon$, take
\[
 R'=\frac{\varepsilon}{2}\left\lceil\frac{2R}{\varepsilon}\right\rceil,
 \qquad\delta=\frac{\varepsilon}{2}.
\]
Then $R\le R'<1$ and $R'+\delta\le R+\varepsilon$. Thus every desired message meets their agreement threshold $(R'+\delta)r$. Testing the distance removes any extra messages. For fixed $\varepsilon$, there are only finitely many choices of $R'$. Taking the largest of the corresponding field constants and exponents gives time and list size $q^{O_\varepsilon(1)}$ at all rates over prime fields $q\ge C_\varepsilon r$.

HKS \cite[Theorem~1.1]{hks} treat $p>t$ and rates bounded away from zero, with agreement threshold $(1+\eta)t$ for a fixed $\eta>0$. They discuss a list size independent of the field size in \cite[Remark~6.4]{hks}. For sufficiently large $r$ and prime $q\ge r$, Jeronimo \cite[Theorem~1.1]{jer} obtained an $r^{O_\varepsilon(1)}$ list bound at all rates with $q^{O_\varepsilon(1)}$ running time.

For sufficiently large $r$ and $p\ge t$, Dao, Kominers and Thaler \cite[Theorem~9.14]{dkt} obtained deterministic decoding at all rates in time polynomial in $r$ and $\log q$ under the field presentation of \cite[Definition~E.1]{dkt}. Their reconstruction from a given differential equation \cite[Theorem~9.11]{dkt} uses isolated solutions of polynomial systems and, for $t\ge2$, also requires the total degree in the derivative variables (including $Y_0$) to be less than $p$. Corollary~\ref{cor:rs} obtains the same qualitative bit complexity by selecting mismatch sets. This selection works with several prefix constraints at a point and with the additional Taylor parameters required when $t>p$ (Section~\ref{sec:bounded-ratio}).

\section{Decoding with Variable Multiplicity}\label{sec:variable}
The interpolation order $d$ in Proposition~\ref{prop:interpolation} is at least $s$, so the reconstruction bound grows with the multiplicity. Once $s$ is sufficiently large in terms of $\varepsilon$, a linear equation of order $O(1/\varepsilon)$ suffices. For $p\ge t$, combining this linear decoder with Theorem~\ref{thm:fixed-intro} for the finitely many smaller values of $s$ gives Theorem~\ref{thm:uniform-intro}.

\subsection{Linear interpolation for large multiplicities}
The linear equation in \cite{glz} uses derivatives of orders $0,\ldots,\ell-1$. A correct prefix of length $\mu_j\ge\ell$ contributes at least $\mu_j-\ell+1$ to the vanishing order. This yields the interpolation threshold in \cite[Eq.~(7)]{glz}.

The characteristic enters when bounding the dimension of the solution space. The condition $s\le p$ in \cite[Definition~II.2]{glz} alone does not suffice for the dimension bound in \cite[Lemma~IV.3]{glz}. For instance, take $q=p=s=5$, $r=3$, $t=6$, $\ell=2$ and the zero received matrix. The polynomial $Q_0=Y_1$ in our indexing satisfies the linear interpolation conditions. Its equation $\hder{1}f=0$ has kernel $\langle 1,X^5\rangle_{\F_5}$ on $\F_5[X]_{<6}$, of dimension $2>\ell-1$. Of these $25$ solutions, only the zero polynomial passes the distance test at radius $e=1$, since the minimum distance is $10$.

We prove the dimension bound for $p\ge t$, with no restriction on $s$ relative to $p$. We then use the correct prefixes to recover the nearby messages and give a separate bound on their number. Lemma~\ref{lem:bounded-kernel} treats the kernel for arbitrary characteristic.
\begin{proposition}\label{prop:linear}
Suppose $p\ge t$ and $1\le\ell\le s$. Let $c=(s-\ell+1)r$, assume $c\ge t$, and set
\[
 D_0=\left\lfloor\frac{c-t+1}{\ell+1}\right\rfloor.
\]
For every received matrix $\recv$ and every integer $e\ge0$ satisfying
\begin{equation}\label{eq:linear-radius-exact}
 e<c-(D_0+t-1),
\end{equation}
a deterministic algorithm finds all $f\in\F_q[X]_{<t}$ with $\dn(\recv,\EV(f))\le e$ in $n^{\ell+O(1)}\operatorname{poly}(\log q)$ bit operations. The list size is at most
\[
 \min\left\{\ell,\ \left(\frac{n}{n-e-t+1}\right)^{\ell-1}\right\}.
\]
For integer $e$, condition~\eqref{eq:linear-radius-exact} is equivalent to
\begin{equation}\label{eq:linear-radius-simple}
 e<\frac{\ell}{\ell+1}\bigl((s-\ell+1)r-t+1\bigr).
\end{equation}
\end{proposition}
\begin{proof}
By the Chinese remainder theorem, the received matrix determines a unique Hermite interpolant $H$ of degree less than $n$ satisfying, for $1\le j\le r$,
\[
 H(X)\equiv\sum_{i=0}^{s-1}y_{i+1,j}(X-\alpha_j)^i
                  \pmod{(X-\alpha_j)^s}.
\]
We seek a nonzero polynomial of the form
\begin{equation}\label{eq:linear-Q}
 Q_0(X,Y_0,\ldots,Y_{\ell-1})
 =A_0(X)+\sum_{i=0}^{\ell-1}A_{i+1}(X)Y_i
\end{equation}
with $\deg A_0\le D_0+t-1$ and $\deg A_i\le D_0$ for $1\le i\le\ell$, subject to the following conditions for $1\le j\le r$.
\begin{equation}\label{eq:linear-local}
 (X-\alpha_j)^{s-\ell+1}\mid
 Q_0(X,H,\hder{1}H,\ldots,\hder{\ell-1}H).
\end{equation}
There are $c$ homogeneous linear conditions and
\[
 D_0+t+\ell(D_0+1)=(D_0+1)(\ell+1)+t-1>c
\]
unknown coefficients. Thus such a nonzero $Q_0$ exists.

Let $\dn(\recv,\EV(f))\le e$ and put $\mu_j=\mu_j(f,\recv)$. Since $(X-\alpha_j)^{\mu_j}$ divides $f-H$, $\hder{i}(f-H)$ is divisible by $(X-\alpha_j)^{\max\{\mu_j-i,0\}}$. By \eqref{eq:linear-Q} and \eqref{eq:linear-local}, the polynomial
\[
 P_f(X)=Q_0(X,f,\hder{1}f,\ldots,\hder{\ell-1}f)
\]
vanishes to order at least $\max\{0,\mu_j-\ell+1\}$ at $\alpha_j$. Summing these orders gives at least
\[
 \sum_j\max\{0,\mu_j-\ell+1\}
 \ge\agr(f,\recv)-(\ell-1)r
 \ge c-e.
\]
Since $\deg P_f\le D_0+t-1<c-e$ by \eqref{eq:linear-radius-exact}, we have $P_f=0$. To compare the two radius conditions, put $a=c-t+1$. Then
\[
 c-(D_0+t-1)=a-\left\lfloor\frac{a}{\ell+1}\right\rfloor
 =\left\lceil\frac{\ell a}{\ell+1}\right\rceil .
\]
This proves the equivalence for integer $e$.

Equating coefficients in $P_f=0$ gives an affine system in the $t$ coefficients of $f$. An inconsistent system gives the empty list. Otherwise the solution space is a translate of the kernel of
\[
 \mathcal L(f)=\sum_{i=0}^{\ell-1}A_{i+1}(X)\hder{i}f(X).
\]
At least one $A_{i+1}$ is nonzero, since otherwise $P_f=A_0\ne0$ for every $f$. Let $h$ be the largest index with $A_{h+1}\ne0$.

We claim that $\dim\ker\mathcal L\le h$ on $\F_q[X]_{<t}$. Otherwise choose $h+1$ independent polynomials in the kernel. Applying Lemma~\ref{lem:prefix-dim} to their span shows that their Hasse Wronskian is nonzero. Yet the equations $\mathcal L(f)=0$ for these polynomials give a nontrivial dependence over $\F_q(X)$ among the rows of the Wronskian matrix, a contradiction.

Gaussian elimination finds a particular solution and a basis of the kernel, whose dimension is at most $h\le\ell-1$. Since $e$ is an integer, \eqref{eq:linear-radius-exact} implies
\[
 e\le c-D_0-t\le n-t.
\]
By Lemma~\ref{lem:affine-pruning}, Algorithm~\ref{alg:prune} now finds exactly the required messages. It tests at most $n^{\ell-1}$ sets of positions, each giving at most one candidate. Hermite interpolation and Gaussian elimination take polynomially many field operations in $n$. Including pruning gives the stated bit complexity.

It remains to bound the output list. The dimension estimate alone bounds the size of the affine space by $q^{\ell-1}$. Since $n-e\ge t$, Lemma~\ref{lem:affine-list} bounds the number of messages in the ball by $(n/(n-e-t+1))^{\ell-1}$. To obtain the bound $\ell$, take $L=\ell$ in Theorem~\ref{thm:average}. The difference between the average-distance threshold and the right-hand side of \eqref{eq:linear-radius-simple} is
\[
 \frac{\ell}{\ell+1}\left(n-c-\frac{(r-1)(\ell-1)}2\right)
 =\frac{\ell(\ell-1)(r+1)}{2(\ell+1)}\ge0.
\]
Thus $\ell+1$ distinct messages cannot all lie within distance $e$ of $\recv$. The average-radius bound controls the number of outputs. The interpolation argument determines the radius at which the algorithm is guaranteed to find them.
\end{proof}

Welch--Berlekamp decoding uses the same Hermite interpolant $H$. Comparing the two arguments explains why the distance test in Algorithm~\ref{alg:prune} can be used beyond the unique-decoding radius.

\begin{remark}\label{rem:wb-pruning}
Let $P=\prod_{j=1}^r(X-\alpha_j)^s$. The Welch--Berlekamp equations for the received matrix $\recv$ are
\[
 EH\equiv N\pmod P,\qquad \deg E\le e,\quad\deg N<t+e.
\]
For two nonzero solution pairs, the polynomial $N_1E_2-N_2E_1$ is divisible by $P$ and has degree less than $t+2e$. It vanishes when $t+2e\le n$, as in the unique decoder of Gu and Zhang~\cite{gz}.

For $t+2e>n$, divisibility by $P$ alone no longer forces the cross product to vanish. Moreover, substituting $f=f_0+\sum_k a_k g_k$ into $N=Ef$ produces products of the $a_k$ with the unknown coefficients of $E$. Algorithm~\ref{alg:prune} avoids these products by solving for the $a_k$ on selected rows. Once the affine space is known, the rank argument requires only $n-e\ge t$.
\end{remark}

\subsection{A decoding example over \texorpdfstring{$\F_{19}$}{F19}}
We now complete the received matrix from Example~\ref{ex:local}. The polynomial $Q_0$ used there is one solution of the linear interpolation system. The resulting equation leaves two free coefficients, so a single received entry no longer suffices to determine a candidate.

\begin{example}\label{ex:decoding}
Take $\pts=(0,1,4,-1,-4)$, $s=10$ and $t=12$ over $\F_{19}$. The code has length $50$, minimum NRT distance $39$ and unique-decoding radius $19$. We seek all messages at distance at most $e=21$ from
\[
 \recv=\begin{pmatrix}
 0&1 &16&17&2\\
 0&11&6 &1 &13\\
 0&17&17&4 &14\\
 0&13&8 &2 &1\\
 0&7 &4 &0 &1\\
 0&6 &9 &18&3\\
 0&6 &7 &5 &13\\
 0&7 &6 &5 &12\\
 0&13&15&16&6\\
 0&17&6 &18&7
 \end{pmatrix}.
\]
The columns follow the order of $\pts$, and the rows correspond to derivative orders $0,\ldots,9$.

\smallskip\noindent\textit{Interpolation.}
Choose $\ell=3$. Then $c=(s-\ell+1)r=40$ and
\[
 D_0=\left\lfloor\frac{40-12+1}{4}\right\rfloor=7,
 \qquad c-(D_0+t-1)=22>21.
\]
Thus \eqref{eq:linear-radius-exact} holds. We seek a nonzero polynomial
\[
 Q_0=A_0(X)+A_1(X)Y_0+A_2(X)Y_1+A_3(X)Y_2
\]
with $\deg A_0\le18$ and $\deg A_i\le7$ for $1\le i\le3$. Write $H_j(T)=\sum_{i=0}^9 y_{i+1,j}T^i$ for the received column at $\alpha_j$. The $40$ linear equations in the $19+3\cdot8=43$ coefficients are given, for $1\le j\le5$, by
\[
 Q_0\bigl(\alpha_j+T,H_j,\partial_T^{(1)}H_j,\partial_T^{(2)}H_j\bigr)
 \equiv0\pmod{T^8},
\]
where $H_j=H_j(T)$ and $\partial_T^{(i)}$ denotes the $i$th Hasse derivative in $T$.

One solution is easy to find by hand. Try $2XY_2+uY_1+vX^{10}$. The constant terms at $1$ and $-1$ give, respectively,
\[
 11u+v=4,\qquad u+v=8,
\]
so $u=-8$ and $v=-3$. For these values the coefficient of $T^k$ in the $j$th congruence is
\[
 \alpha_j(k+1)(k+2)y_{k+3,j}
 +(k+1)(k-8)y_{k+2,j}
 -3\binom{10}{k}\alpha_j^{10-k}.
\]
To verify all five congruences at once, let $(c_1,\ldots,c_5)=(0,0,0,1,1)$. By the binomial theorem, the displayed columns satisfy
\[
 H_j(T)\equiv(\alpha_j+T)^{11}+c_j(\alpha_j+T)^9\pmod{T^{10}}.
\]
The operator $2X\hder{2}-8\hder{1}$ sends $X^{11}$ to $3X^{10}$ and $X^9$ to zero. Since taking a Hasse derivative of order at most two reduces the order of vanishing by at most two, all five congruences hold modulo $T^8$. Thus the linear system admits
\[
 Q_0=2XY_2-8Y_1-3X^{10}.
\]
Example~\ref{ex:local} used its square to illustrate one local condition. Here $Q_0$ itself satisfies all five congruences for the linear decoder.

\smallskip\noindent\textit{Solving the differential equation.}
Every message in the ball has agreement at least $50-21=29$. As in Proposition~\ref{prop:linear}, the polynomial
\[
 P_f(X)=2X\hder{2}f(X)-8\hder{1}f(X)-3X^{10}
\]
has at least $29-2\cdot5=19$ zeros counted with multiplicity. Since $\deg P_f\le10$, it vanishes identically. For $f=\sum_{i=0}^{11}a_iX^i$, we thus have
\[
 \sum_{i=1}^{11}i(i-9)a_iX^{i-1}=3X^{10}.
\]
As $11(11-9)=3$ in $\F_{19}$, we get $a_{11}=1$. Only $a_0$ and $a_9$ are free. The $19^2$ solutions are
\[
 f_{a,b}(X)=X^{11}+a+bX^9,\qquad (a,b)\in\F_{19}^2.
\]
The polynomial $X^9+X^{10}+X^{11}$ in Example~\ref{ex:local} passes the local test at zero, but its $X^{10}$ coefficient excludes it from this solution space.

\smallskip\noindent\textit{Pruning.}
Apply Algorithm~\ref{alg:prune} with $f_0=X^{11}$, $g_1=1$ and $g_2=X^9$. At $0$, the function value and ninth derivative give $a=0$ and $b=0$, respectively. At the other four points, $\alpha^9=1$ for $\alpha=1,4$ and $\alpha^9=-1$ for $\alpha=-1,-4$. After subtracting the contribution of $X^{11}$, the function values give $a+b=0$ or $a-b=-1$. For $1\le i\le9$, the equation at derivative order $i$ is
\[
 b\binom9i\alpha^{9-i}
 =y_{i+1,j}-\binom{11}i\alpha^{11-i},\qquad \alpha=\alpha_j.
\]
For $\alpha=1,4$ this reduces to $b=0$, and for $\alpha=-1,-4$ it reduces to $b=1$. We are left with five distinct nontrivial equations
\[
 a=0,\qquad a+b=0,\qquad a-b=-1,\qquad b=0,\qquad b=1.
\]
At $0$, derivative orders $1$ through $8$ give eight zero rows. The five equations above occur $1,2,2,19,18$ times, respectively, since $b=0$ occurs $1+2\cdot9$ times and $b=1$ occurs $2\cdot9$ times. The last two equations have the same coefficient vector. After scaling each nonzero row to make its first nonzero coefficient equal to one, the vectors $(1,0)$, $(1,1)$, $(1,-1)$ and $(0,1)$ occur $1,2,2,37$ times, respectively. Scaling preserves nonsingularity, and any two of these four vectors are linearly independent. Among the $\binom{50}{2}$ pairs of rows, the number of nonsingular pairs is therefore
\[
 (1+2+2)\cdot37+1\cdot2+1\cdot2+2\cdot2=193.
\]
 We solve the corresponding pairs of equations. For example, $a+b=0$ and $a-b=-1$ give $(a,b)=(9,10)$. Removing duplicates before testing distances leaves five candidates.

\smallskip\noindent\textit{Distance test.}
The table gives the prefix lengths in the order of $\pts$. A match at order $i$ contributes to agreement only if all lower orders in that column also match.
\begin{center}
\begin{tabular}{@{}ccc@{}}
\toprule
$(a,b)$ & $(\mu_1,\mu_2,\mu_3,\mu_4,\mu_5)$ & $\dn(\recv,\EV(f_{a,b}))$\\
\midrule
$(0,0)$  & $(10,10,10,0,0)$ & $20$\\
$(0,1)$  & $(9,0,0,10,10)$  & $21$\\
$(-1,1)$ & $(0,1,1,0,0)$    & $48$\\
$(-1,0)$ & $(0,0,0,1,1)$    & $48$\\
$(9,10)$ & $(0,1,1,1,1)$    & $46$\\
\bottomrule
\end{tabular}
\end{center}
For instance, $(9,10)$ matches all four function values away from $0$ but none of the corresponding first derivatives. Its agreement is only $4$. The output list in $\F_{19}[X]_{<12}$ is therefore
\[
 \{f:\dn(\recv,\EV(f))\le21\}
 =\{X^{11},X^{11}+X^9\}.
\]
Both messages lie beyond the unique-decoding radius. Only five of the $361$ solutions required a distance test.

\smallskip\noindent\textit{Maximum list size.}
The interpolation used $\ell=3$, but we may take $L=2$ in Theorem~\ref{thm:average}. For any three distinct messages and any center the average distance is at least
\[
 \frac23\left(50-12+1-\frac{5-1}{2}\right)=\frac{74}{3}>24.
\]
Thus every ball of radius $24$ contains at most two codewords. The two messages above already occur at radius $21$. For this code the maximum list size is therefore exactly two at every integer radius from $21$ through $24$.
\end{example}

\subsection{A decoder uniform in \texorpdfstring{$s$}{s}}
The two terms in \eqref{eq:old-gap} determine how to choose the interpolation order and when to switch decoders. We first choose $\ell$ to control the first term. We then take $s$ large enough to control the second.
\begin{proof}[Proof of Theorem~\ref{thm:uniform-intro}]
Fix $\varepsilon$ and set
\begin{equation}\label{eq:large-s-threshold}
 \ell=\left\lceil\frac4\varepsilon\right\rceil,
 \qquad S=\left\lceil\frac{4\ell}{\varepsilon}\right\rceil.
\end{equation}
If $s<S$, use Theorem~\ref{thm:fixed-intro}. Since $S=O(\varepsilon^{-2})$, we have $\log(2s)=O(\log(2/\varepsilon))$ in this branch. Substitution gives the stated uniform bounds.

Suppose $s\ge S$. Then $\ell\le s$ and $(\ell-1)/s<\varepsilon/4$. Hence $c/n=1-(\ell-1)/s>1-\varepsilon\ge R$, so $c\ge t$ as required by Proposition~\ref{prop:linear}. By \eqref{eq:old-gap},
\begin{align*}
 (1-R)-\frac{\ell}{\ell+1}
       \left(\frac{s-\ell+1}{s}-R\right)
 &=\frac{1-R}{\ell+1}+\frac{\ell(\ell-1)}{s(\ell+1)}\\
 &\le\frac1{\ell+1}+\frac\ell s
 <\frac\varepsilon2.
\end{align*}
Consequently $e=\lfloor(1-R-\varepsilon)n\rfloor$ satisfies \eqref{eq:linear-radius-simple}. Proposition~\ref{prop:linear} gives a deterministic decoder using $n^{O(1/\varepsilon)}\operatorname{poly}(\log q)$ bit operations by applying Algorithm~\ref{alg:prune} to the resulting affine solution space, if nonempty. The same proposition bounds the output list by $\ell=\lceil4/\varepsilon\rceil$. Taking the larger running time exponent over the two branches proves the theorem.
\end{proof}

We record the quantitative guarantee in the range where the transmitted derivatives suffice for linear interpolation.
\begin{corollary}\label{cor:large-s-bit}
Fix $0<\varepsilon<1$ and let $\ell,S$ be as in \eqref{eq:large-s-threshold}. Suppose $s\ge S$, $1\le t\le(1-\varepsilon)n$, $p\ge t$ and $\pts$ consists of $r$ distinct elements of $\F_q$. Given any received matrix, a deterministic algorithm finds all messages within NRT distance $\lfloor n-t-\varepsilon n\rfloor$ in
\[
 n^{O(1/\varepsilon)}\operatorname{poly}(\log q)
\]
bit operations. The list has size at most $\min\{\ell,\varepsilon^{-(\ell-1)}\}\le\lceil4/\varepsilon\rceil$.
\end{corollary}
\begin{proof}
The estimates for $s\ge S$ in the proof of Theorem~\ref{thm:uniform-intro} give $c\ge t$ and \eqref{eq:linear-radius-simple} for this choice of $\ell$. Proposition~\ref{prop:linear} gives the bound $\ell$. Its affine list bound also applies, with $n/(n-e-t+1)\le1/\varepsilon$ because $n-e-t+1\ge\varepsilon n+1$.
\end{proof}

\subsection{Comparison of the decoding radii}\label{subsec:compare}
For $0<R<1$ and fixed transmitted multiplicity $s$, the gap between $1-R$ and the best radius in \eqref{eq:old-radius} is
\[
 \Delta_s(R)=\min_{1\le\ell\le s}
 \left\{\frac{1-R}{\ell+1}+\frac{\ell(\ell-1)}{s(\ell+1)}\right\}.
\]
We can minimize over all $\ell$ here because a negative value of $\rho_\ell$ cannot improve on $\rho_1>0$. By Theorem~\ref{thm:fixed-intro}, any choice $0<\varepsilon<\Delta_s(R)$ improves the guaranteed relative radius by $\Delta_s(R)-\varepsilon$ under the common field hypotheses, before rounding to an integer number of errors.

To see how this gain depends on $s$, put $u=\ell+1$. Then
\[
 \frac{1-R}{\ell+1}+\frac{\ell(\ell-1)}{s(\ell+1)}
 =\frac1s\left(u-3+\frac{s(1-R)+2}{u}\right).
\]
Write $g(u)$ for the right-hand side. For an exact integer minimum, compare the floor and ceiling of $\sqrt{s(1-R)+2}$ after restricting both to $[2,s+1]$. Indeed,
\[
 g(u+1)-g(u)=\frac{1}{s}\left(1-\frac{s(1-R)+2}{u(u+1)}\right).
\]
For fixed $0<R<1$ and large $s$, either adjacent integer gives the same leading term. Thus
\[
 \Delta_s(R)=2\sqrt{\frac{1-R}{s}}+O_R(s^{-1}).
\]
To compare the two Johnson bounds with the linear decoder, fix $s$ and let $n,q$ tend to infinity at rate $R\in(0,1)$. By Proposition~\ref{prop:mds}, $\delta=1-R+1/n$. Since $\theta$ and $\beta$ both tend to $1$, the radii in Section~\ref{subsec:Johnson} satisfy
\[
 J_{\rm BP}(\delta)\longrightarrow 1-\sqrt R,\qquad
 J_{\rm GLZ}(\delta)\longrightarrow 1-\sqrt{1-\frac{1-R}{s}}.
\]
Thus the two benchmarks behave differently as the multiplicity increases.

\begin{example}\label{ex:radii}
Take $R=1/2$ and $\varepsilon=0.01$. The first two radius columns give the limiting Johnson radii. The last two give the optimized radius in \eqref{eq:old-radius} and the radius of Theorem~\ref{thm:fixed-intro}, respectively.
\begin{center}
\ifCLASSOPTIONtwocolumn
 \footnotesize
 \setlength{\tabcolsep}{3pt}
\fi
\begin{tabular}{@{}rrrrrr@{}}
\toprule
$s$ & Optimal $\ell$ & $J_{\rm GLZ}$ & $J_{\rm BP}$ & $\max_\ell\rho_\ell$ & $1-R-\varepsilon$\\
\midrule
2  & 1 & $0.13397$ & $0.29289$ & $1/4=0.25000$ & $0.49$\\
16 & 2 & $0.01575$ & $0.29289$ & $7/24\approx0.29167$ & $0.49$\\
64 & 5 & $0.00391$ & $0.29289$ & $35/96\approx0.36458$ & $0.49$\\
\bottomrule
\end{tabular}
\end{center}
For $s=16$, the linear decoder exceeds $J_{\rm GLZ}$ but falls just short of $J_{\rm BP}$. For $s=64$, it exceeds both. Theorem~\ref{thm:fixed-intro} exceeds both in all three cases. The table compares theoretical radii. Section~\ref{sec:fields} quantifies the interpolation order in the proof for $s=16$.
\end{example}
\section{Field Conditions and Complexity}\label{sec:fields}
Passing to an extension field allows more evaluation points but does not change which binomial coefficients vanish in the Taylor recursion. We examine where the proofs of Theorems~\ref{thm:fixed-intro} and~\ref{thm:uniform-intro} use $p\ge t$ and how the running time depends on $s$ and $\log q$. For fixed $s$, we also compare the joint count of the interpolation constraints with the count obtained by treating the two groups of variables separately.

\subsection{The role of the characteristic}
The Taylor identities, interpolation, support selection and affine pruning hold over every finite field. In \eqref{eq:recurrence} we invert $\binom{h+k}{h}$ only for $h+k<t\le p$. The ordinary partial derivative in Lemma~\ref{lem:regular} is nonzero because $B<p$. Algorithm~\ref{alg:fixed} reaches that step only when $t>B$. Both the average-radius bound and the linear decoder use Lemma~\ref{lem:prefix-dim}. All degree differences and factorials in its Wronskian calculation are nonzero in $\F_q$ because the degrees are distinct and strictly less than $t$. These arguments include the boundary case $p=t$.

Even when $p\ge t$, there need not be a point $u\in\F_q$ at which the polynomial $G$ in Lemma~\ref{lem:regular} satisfies $G(u)\ne0$. For example, let $p=q=t=3$ and $Q=(X^3-X)(Y_1-X)$. Its solutions are $2X^2+c$ with $c\in\F_3$. The partial $Q_{Y_1}=X^3-X$ vanishes at all three field elements but is nonzero as a polynomial. The choice of a transcendental center in Lemma~\ref{lem:coverage} covers all three solutions.

For $p<t$, the kernel of $\hder{1}$ on $\F_q[X]_{<t}$ consists of polynomials in $X^p$ and has dimension $\lfloor(t-1)/p\rfloor+1=\lceil t/p\rceil$. This dimension is independent of the extension degree and stays bounded as long as $t/p$ does.

For $q=p^a$ the evaluation points require $r\le q$. No bound $s<p$ is needed. In particular, derivatives of orders at least $t$ vanish identically for all messages, so a nonzero entry received at such an order affects the distance if it is the first mismatch in its column. At full length $r=q$, the condition $p\ge t$ is equivalent to $Rs\le p/q$, and $t\le\kappa p$ is equivalent to $Rs\le\kappa p/q$.

\subsection{Dependence on the multiplicity and the field size}
For $s<S$ with $S$ as in \eqref{eq:large-s-threshold}, the exponent of $n$ in Algorithm~\ref{alg:fixed} is $O(B)$ in the direct branch and $O(d)$ in the reconstruction branch. By \eqref{eq:parameter-size}, both are at most $\exp(O(\log(2/\varepsilon)/\varepsilon))$ uniformly in $s$ and the rate. In the latter branch the algorithm selects sets by elimination over $\F_q$. It never enumerates the expansion center or the initial derivatives. The rational function field in Lemma~\ref{lem:coverage} is used only in the proof.

For $s\ge S$ the linear equation has an affine solution space of dimension at most $\ell-1=O(1/\varepsilon)$ whenever it is consistent. The search over sets of positions takes $n^{O(1/\varepsilon)}\operatorname{poly}(\log q)$ bit operations. Theorem~\ref{thm:average} bounds the number of outputs by $\ell=\lceil4/\varepsilon\rceil$ at the radius in Proposition~\ref{prop:linear}. This bound on the final list does not reduce the number of row sets tested by Algorithm~\ref{alg:prune}. In both branches the only dependence of the running time on $q$ comes from representing, comparing and operating on field elements.

To see the effect of counting jointly, consider the bound obtained by counting $(a,\mathbf e)$ in \eqref{eq:local-conditions} and $\mathbf c$ with $\sum_{j=h}^d jc_j\le W+mh-1$ separately. Denote the product of these counts by $P_h(W)$. Take $W=\lfloor\lambda m\rfloor$ with $\lambda>0$. For fixed $d,h,\lambda$, the ratio of the two bounds satisfies
\[
 \lim_{m\to\infty}\frac{N_h(W)}{P_h(W)}
 =\frac{(h+1)!(\lambda+h)^{h+1}}
 {h^{h+1}(d+2)(d+1)^h}.
\]
Indeed, a simplex $\sum_{i=1}^k w_i x_i\le V$ in the nonnegative orthant with fixed positive weights has volume $V^k/(k!\prod_iw_i)$. Its lattice count lies between this volume and the volume with $V$ replaced by $V+\sum_iw_i$, by attaching a unit cube to each lattice point. In the ratio the weights $h,\ldots,d$ cancel. The remaining weight products are $(d+1)^h$ for \eqref{eq:Nh-bound} and $(d+1)!/(d+1-h)!$ for the separate count, giving the formula. For fixed $h$ and $\lambda$ of order $d/\log d$, this ratio of leading terms is $O_h((\log d)^{-h-1})$ as $d$ grows. The finite test in Lemma~\ref{lem:finite-test} does not require this limit.

The sufficient order in \eqref{eq:explicit-parameters} can be large. We illustrate the effect of the relative margin using $s=16$ and $\varepsilon=0.01$ from Example~\ref{ex:radii}. In both calculations we apply Lemma~\ref{lem:finite-test} directly, so the more restrictive interval for $d$ in \eqref{eq:order-choice} is unnecessary.

First, fix the relative margin independently of the rate by taking $R_0=\eta=\varepsilon/2$ and $u=t+\lfloor\varepsilon n/2\rfloor$. This gives $u/n\ge R_0$ and $(1+\eta)u\le t+\varepsilon n$. Taking $d=10^{550}$ and $m=1263d$ gives
\[
 \Delta\ge1263(1.005)-1-\log d>1.89,\qquad
 \theta<1/16 .
\]
At $\theta=1/16$ the terms $(h-1)!\,\theta^h$ decrease for $1\le h\le16$, so their sum is at most $1/16+15/256<1/8$. Thus the left side of \eqref{eq:d-choice} is less than $0.26$ and the right side exceeds $0.08(1.89)^2>0.28$.

With \eqref{eq:pad}, we can take $d=10^{170}$ and $m=389d$ at every rate. Indeed, $\delta=0.01$, $\theta<1/7$ and
\begin{align*}
 \rho\Delta
 &\ge389(0.0099)+\rho(389-1-\log d)\\
 &\ge389(0.0099)+388-170\log 10>0.41 .
\end{align*}
At $\theta=1/7$ the consecutive ratios $h/7$ increase, so the largest term among $2\le h\le16$ occurs at an endpoint. Both $1/49$ and $15!/7^{16}$ are less than $0.04$. The sum in \eqref{eq:d-choice} is therefore less than $1/7+15(0.04)<0.75$, while $16\rho\Delta^2>16(0.41)^2>2.68$. This proves \eqref{eq:d-choice}. The numerical estimates above use only $2.30258<\log 10<2.30259$, $1-\exp(-1)>0.63$ and $\exp(x)\ge\sum_{i=0}^6 x^i/i!$ for $x\ge0$. These orders remain too large for practical use. The estimates give no lower bound on the order needed for interpolation.

\section{Decoding and List Size for Bounded \texorpdfstring{$t/p$}{t/p}}\label{sec:bounded-ratio}

When $t>p$, a vanishing binomial coefficient can interrupt the Taylor recursion in the nonlinear decoder or enlarge the kernel of the linear equation. Counting the indices at which this can happen gives bounds for both decoders under the hypothesis $t\le\kappa p$. For large $s$, we also obtain a list size bound polynomial in $1/\varepsilon$ for fixed $\kappa$ and show how the bound depends on the rate and the number of evaluation points.

\begin{theorem}\label{thm:bounded-ratio}
Fix a positive integer $\kappa$ and a rational $0<\varepsilon<1$. Let $n=rs$, $p=\operatorname{char}\F_q$ and
\[
 1\le t\le(1-\varepsilon)n,\qquad t\le\kappa p.
\]
Given $t$, a vector $\pts$ of $r$ distinct points of $\F_q$ and $\recv\in\Mat_{s\times r}(\F_q)$, a deterministic algorithm returns exactly
\[
 \{f\in\F_q[X]_{<t}:\dn(\recv,\EV(f))\le\lfloor n-t-\varepsilon n\rfloor\}.
\]
With the field representation of Section~\ref{sec:intro}, the bit complexity and list size are bounded, respectively, by
\[
 n^{\kappa\exp(O(\log(2/\varepsilon)/\varepsilon))}\operatorname{poly}(\log q)
 \quad\text{and}\quad n^{\kappa\exp(O(\log(2/\varepsilon)/\varepsilon))},
\]
uniformly in $s$ and the rate. For each fixed $s$, one can also take $\kappa\exp(O(\log(2s)/\varepsilon))$ as the exponent of $n$ in both bounds.
For $\ell=\lceil4/\varepsilon\rceil$ and $s\ge S=\lceil4\ell/\varepsilon\rceil$, the bit complexity is $n^{O(\kappa/\varepsilon)}\operatorname{poly}(\log q)$ and the list size is $O_\kappa(\varepsilon^{-(\kappa+1)})$. If also $R\ge R_0>0$, the list size is $O_{\kappa,R_0}(\varepsilon^{-2})$.
\end{theorem}

For $s=1$ the theorem extends Corollary~\ref{cor:rs} to Reed--Solomon codes with $t\le\kappa p$. For $s\ge S$, Corollary~\ref{cor:large-s-bit} gives the bound $\ell$ if $p\ge t$. Proposition~\ref{prop:ratio-average} gives two further conditions under which the same bound holds.

\subsection{The Taylor coefficients left undetermined}\label{subsec:exceptional}

For an integer $h\ge0$, define
\begin{equation}\label{eq:exceptional}
 J_h=\left\{j\in\NN:j<t,\ \binom jh=0\ \text{in }\F_q\right\},
\end{equation}
with $\binom jh=0$ for $j<h$. If $h<p$, the product $j(j-1)\cdots(j-h+1)/h!$ vanishes in $\F_q$ precisely when $j\bmod p<h$. In particular $J_0$ is empty. Writing $t=ap+b$ with $0\le b<p$ gives
\[
 |J_h|=ah+\min\{b,h\}\quad (h<p).
\]
For $h<p$ this is at most $\lceil t/p\rceil h$. For $h\ge p$ we use $|J_h|\le t$. Hence whenever $t\le\kappa p$,
\begin{equation}\label{eq:exceptional-count}
 |J_h|\le\min\{t,\kappa h\}\quad\text{for every }h\ge0.
\end{equation}
For $h<t$, the set $J_h$ contains $0,\ldots,h-1$ and omits $h$. In the nonlinear recursion these first $h$ coefficients are already among the initial data. Only the indices in $J_h$ above $h$ require extra parameters, at most $(\kappa-1)h$ in all.

\begin{proposition}\label{prop:bounded-recovery}
Suppose $1\le t\le\min\{n,\kappa p\}$, $0\le d<\min\{t,p\}$, $1\le B<p$ and $0\le e\le n-t$. Let $Q$ be a nonzero polynomial in $\F_q[X,Y_0,\ldots,Y_d]$ of $X$-degree at most $D$ and total $Y$-degree at most $B$. All messages of degree less than $t$ satisfying \eqref{eq:ode} and the distance bound $\dn(\recv,\EV(f))\le e$ can be found deterministically in $\operatorname{poly}_{\kappa,d,B}(n,D+1,\log q)$ bit operations. Their number is at most
\begin{equation}\label{eq:bounded-list}
 (B+1)^{d+1}\binom{nL+\kappa d+3}{\kappa d+3},
 \qquad L=(2(D+B)+1)t .
\end{equation}
\end{proposition}

\begin{proof}
For each solution, the minimum-degree argument in the proof of Lemma~\ref{lem:regular} provides a mixed partial $F$ with highest variable $Y_h$ such that $F$ vanishes along the solution and $G=F_{Y_h}(X,f,\ldots,\hder{h}f)$ does not vanish identically. That argument uses only $B<p$.

For each $F\in\mathcal D(Q)$ depending on some $Y_i$, let $h$ be the largest such index. Keep $a_i=b_i$ for $0\le i\le h$ and form the truncations $V_{i,k}$ in \eqref{eq:trunc}. For $1\le k<t-h$, set
\[
 C_k=[T^k]F(U+T,V_{0,k},\ldots,V_{h,k}).
\]
Replace \eqref{eq:recurrence} by
\begin{equation}\label{eq:bounded-recursion}
 a_{h+k}=
 \begin{cases}
 w_{h+k}, & h+k\in J_h,\\[2pt]
 -z\displaystyle\binom{h+k}{h}^{-1} C_k,& h+k\notin J_h .
 \end{cases}
\end{equation}
Each $w_j$ is a new indeterminate. The family $\Phi_F$ in \eqref{eq:family} now uses the parameter vector
\[
 \mathbf z=(U,b_0,\ldots,b_h,z,(w_j)_{j\in J_h,\,j>h}).
\]
There are $\nu=h+3+(|J_h|-h)=|J_h|+3\le\kappa d+3$ parameters, since the first $h$ indices of $J_h$ already occur among the initial data.

\smallskip\noindent\textit{Coverage.}
For a solution $f$, choose $F$ as above. Take $\xi$ transcendental over $\F_q$ and specialize $U=\xi$, $b_i=\hder{i}f(\xi)$, $z=1/G(\xi)$ and $w_j=\hder{j}f(\xi)$. Suppose the coefficients below $h+k$ are correct. By the Hasse derivative identity \eqref{eq:composition}, the coefficient of $T^k$ in the expansion of the equation for $F$ gives
\[
 0=[T^k]F(\xi+T,V_{0,k},\ldots,V_{h,k})
    +\binom{h+k}{h}G(\xi)\hder{h+k}f(\xi)
\]
after specialization. The new Taylor coefficient can occur only once and only in the last argument, as in Lemma~\ref{lem:coverage}. If $h+k\notin J_h$, the second line of \eqref{eq:bounded-recursion} determines this coefficient. Otherwise the displayed equation constrains earlier coefficients alone. We omit that constraint and the chosen $w_{h+k}$ supplies the correct coefficient. Induction gives $\Phi_F=f$. Setting every exceptional coefficient to zero could lose solutions. For instance, $X^p$ solves $\hder{1}f=0$ when $t>p$ and its coefficient of $T^p$ at every center is one.

\smallskip\noindent\textit{Degrees and selection.}
Put $C=D+B$. An exceptional step contributes a polynomial of degree one, which satisfies $1\le2Ck-C+1$. At each later step an occurrence of $a_{h+v}$ with $v>0$ in $V_{i,k}$ carries $T^{h+v-i}$ even if $a_{h+v}$ was introduced as a new parameter. Hence $v\le k-1$ and the sum of these $v$'s in a contribution to $[T^k]$ is at most $k$. The induction in \eqref{eq:induction} gives the same bounds \eqref{eq:parameter-degree} in all $\nu$ variables. Before extraction, a partial product has parameter degree at most $D+BL$ and uses at most $(k+1)\binom{D+BL+\nu}{\nu}$ field elements modulo $T^{k+1}$.

Form \eqref{eq:mismatches} and apply Lemma~\ref{lem:patterns} with this $\nu$. It retains the actual mismatch set of every solution, including those witnessed over $\F_q(\xi)$. For a retained set $S$ with $\sum_j\mu_j(S)\ge n-e$, solve \eqref{eq:prefix-system} over $\F_q$. The difference of any two solutions vanishes with total multiplicity at least $n-e\ge t$, so the system has at most one solution. In particular the true mismatch set of each desired message recovers that message. Check the original identity \eqref{eq:ode} and the distance, and remove duplicates. Thus the omitted constraints cannot cause a false output. There are at most $(B+1)^{d+1}$ families. Each contributes at most $\binom{nL+\nu}{\nu}$ retained sets, which proves \eqref{eq:bounded-list}. For fixed $\kappa,d,B$, the number of variables $\nu$ is bounded and the degree bounds are polynomial in $n$ and $D+1$. The dense polynomial operations, the elimination in Lemma~\ref{lem:patterns} and the linear systems therefore have the stated cost. One may compute the binomial coefficients by Pascal's recurrence in $\F_q$. The algorithm works over $\F_q$ throughout and never enumerates the parameter values.
\end{proof}

For example, take $p=3$, $t=7$ and $Q=Y_2-1$. Here $J_2=\{0,1,3,4,6\}$. The recursion starts with $a_0,a_1,a_2$ and introduces $w_3,w_4,w_6$. It gives $a_5=0$ since $\binom52=1$ in $\F_3$. Indeed, in the coordinate $T=X-U$ the equation reads
\[
 \hder{2}f(U+T)=a_2+a_5T^3=1.
\]
The identity test forces $a_2=1$. The other five coefficients are unrestricted by this equation.

\subsection{The kernel of the linear equation}\label{subsec:kernel-extended}

For the linear decoder the same index set bounds the dimension of the solution space. For $h<t$, the constant term of the equation at a suitable center already determines the coefficient of order $h$ from the preceding ones.

\begin{lemma}\label{lem:bounded-kernel}
Over any finite field $\F_q$, let $A_1,\ldots,A_{h+1}\in\F_q[X]$ with $A_{h+1}\ne0$, and put
\[
 \mathcal L(f)=\sum_{i=0}^h A_{i+1}(X)\hder{i}f(X).
\]
On $\F_q[X]_{<t}$ we have $\dim\ker\mathcal L\le |J_h|$. Equality holds for $\mathcal L=\hder{h}$.
\end{lemma}
\begin{proof}
If $h\ge t$, then $|J_h|=t$, so the bound is immediate and $\hder{h}$ is the zero map. Assume $h<t$. Extend scalars to $K=\F_q(\xi)$, with $\xi$ transcendental. The matrix of $\mathcal L$ in monomial bases has entries in $\F_q$, so its rank and the dimension of its kernel are unchanged by this extension.

For a kernel element over $K$, write $f(\xi+T)=\sum_{j=0}^{t-1}a_jT^j$. The derivatives are taken in $X$ with $\xi$ held fixed. For $h\le j<t$ we have
\begin{align*}
 0&=[T^{j-h}]\mathcal L(f)(\xi+T)\\
  &=\sum_{i=0}^h\sum_{v=i}^{j-h+i}
       \binom vi a_v\,\hder{j-h+i-v}A_{i+1}(\xi).
\end{align*}
Only $i=h$ can give $v=j$. The coefficient of $a_j$ is therefore $A_{h+1}(\xi)\binom jh$. As $A_{h+1}(\xi)\ne0$, each $a_j$ with $j\notin J_h$ is determined by its predecessors. Thus projection onto $(a_j)_{j\in J_h}$ is injective on the kernel over $K$. For the pure derivative, the monomials $X^j$ with $j\in J_h$ form a basis of the kernel, proving equality.
\end{proof}

\subsection{Decoding for arbitrary multiplicity}\label{subsec:bounded-proof}

\begin{proof}[Proof of Theorem~\ref{thm:bounded-ratio}]
Set $e=\lfloor n-t-\varepsilon n\rfloor$ and choose $\ell,S$ by \eqref{eq:large-s-threshold}.

\smallskip\noindent\textit{The case $s<S$.}
Choose $d,m$ by \eqref{eq:explicit-parameters}, compute \eqref{eq:pad} and set $B=\lceil m(1+\eta)\rceil$. If $t\le\kappa B$, run Algorithm~\ref{alg:prune} on the full space $\F_q[X]_{<t}$. By Lemma~\ref{lem:affine-pruning} this takes $n^{t+O(1)}\operatorname{poly}(\log q)$ bit operations and gives at most $\binom nt\le n^{\kappa B}$ messages.

Otherwise $p\ge t/\kappa>B\ge d$. Choose $W$ and construct $Q$ at dimension $u$ as in Step~2 of Algorithm~\ref{alg:fixed}. Proposition~\ref{prop:interpolation} and Corollary~\ref{cor:vanishing} hold over every finite field. By \eqref{eq:pad-agreement}, every desired message satisfies \eqref{eq:ode}. We have $\deg_X Q<Bu$ and total $Y$-degree at most $B$. Apply Proposition~\ref{prop:bounded-recovery} with the original dimension $t$ and $D=Bu$. No condition on $u/p$ is needed.

As in the proof of Theorem~\ref{thm:fixed-intro}, interpolation takes $n^{O(d)}$ field operations. The two sizes in \eqref{eq:array-sizes} are now $n^{O(\kappa d)}$ since $\nu=|J_h|+3\le\kappa d+3$ and $D+BL,nL=O(n^4)$. The same dense arithmetic and elimination therefore take $n^{O(\kappa d)}\operatorname{poly}(\log q)$ bit operations. Equation~\eqref{eq:bounded-list} gives at most $n^{O(\kappa d)}$ messages. Combining the two cases using \eqref{eq:parameter-size} gives an exponent of at most $\kappa\exp(O(\log(2s)/\varepsilon))$. This argument works for every fixed $s$. For $s<S$, the inequality $\log(2s)=O(\log(2/\varepsilon))$ gives the uniform bounds.

\smallskip\noindent\textit{The case $s\ge S$.}
The estimates in the proof of Theorem~\ref{thm:uniform-intro} give $c\ge t$ and \eqref{eq:linear-radius-simple}. The construction of \eqref{eq:linear-Q} and its vanishing on all nearby messages in the proof of Proposition~\ref{prop:linear} use only Hasse identities and degree bounds. Solve the resulting affine system over $\F_q$. If it is inconsistent, return the empty list. Otherwise some $A_{i+1}$ is nonzero, since a nonzero $A_0$ alone would make the system inconsistent.

Let $h\le\ell-1$ be the highest index with $A_{h+1}\ne0$. By Lemma~\ref{lem:bounded-kernel} and \eqref{eq:exceptional-count} the affine dimension is at most $\kappa h$. Algorithm~\ref{alg:prune} and Lemmas~\ref{lem:affine-pruning} and~\ref{lem:affine-list} therefore give the full list in $n^{\kappa(\ell-1)+O(1)}\operatorname{poly}(\log q)$ bit operations, with at most
\[
 \left(\frac{n}{n-e-t+1}\right)^{\kappa(\ell-1)}
 \le\varepsilon^{-\kappa(\ell-1)}
\]
messages. The claimed running time follows from $\ell=O(1/\varepsilon)$.

\smallskip\noindent\textit{Counting the returned messages.}
The preceding estimate uses only the dimension of the affine solution space. For high-degree univariate multiplicity codes on the whole prime field with $s<q$, Kopparty, Ron-Zewi, Saraf and Wootters~\cite{krsw} studied subspaces closed under multiplication by $X^q$ up to a degree cutoff and counted leading degrees modulo $q$. Our evaluation set is arbitrary, and each prefix must be counted separately. To improve its dependence on $\varepsilon$, we group the leading degrees of the kernel elements into intervals of length $p$. Within each interval, distinct degrees are distinct modulo $p$. This lets us apply the Wronskian calculation in the proof of Lemma~\ref{lem:prefix-dim} separately to each interval.

Let $\mathcal C$ be the list returned by the decoder. For $\mathcal P\subseteq\mathcal C$, write $V(\mathcal P)$ for the $\F_q$-span of the differences of its members. As all members solve the same affine equation, $V(\mathcal P)\subseteq\ker\mathcal L$, where $\mathcal L$ is the homogeneous operator of order $h$ in Lemma~\ref{lem:bounded-kernel}. Put $m=\lceil t/p\rceil\le\kappa$. For any subspace $V\subseteq\ker\mathcal L$, set $V_m=\{0\}$. For $0\le i<m$ define
\[
 V_i=V\cap\F_q[X]_{<t-ip},\qquad
 a_i=\dim V_i-\dim V_{i+1}.
\]
Choose a complement $B_i$ of $V_{i+1}$ in $V_i$. When $a_i>0$, elimination gives a basis of $B_i$ with distinct degrees in $[t-(i+1)p,t-ip)$. Thus $a_i\le p$, and the Vandermonde determinant in the proof of Lemma~\ref{lem:prefix-dim} is nonzero. In particular the Hasse Wronskian of this basis is nonzero. If $a_i>h$, the equations $\mathcal L(g)=0$ for the basis elements $g$ give a nontrivial relation over $\F_q(X)$ among the first $h+1$ rows of the Wronskian matrix. Hence
\begin{equation}\label{eq:layer-rank}
 a_i\le h\le\ell-1.
\end{equation}

Write $H_\sigma=H_{j,k}$ for the subspace associated with the prefix $\sigma=(j,k)$ in Section~\ref{subsec:average}. For $a_i>0$ the Wronskian has degree at most $a_i(t-ip-1)-\binom{a_i}{2}$. Counting its zeros at the evaluation points as in the second part of the proof of Lemma~\ref{lem:prefix-dim} gives
\[
 \sum_\sigma\dim(B_i\cap H_\sigma)
 \le a_i(t-ip-1)+(r-1)\binom{a_i}{2}.
\]
This also holds for $a_i=0$. The prefix evaluation map on $V_i$ has rank at least that of its restriction to $B_i$. Thus $\dim(V_i\cap H_\sigma)\le\dim V_{i+1}+\dim(B_i\cap H_\sigma)$. By \eqref{eq:layer-rank} and $(\ell-1)/(2s)<\varepsilon/8$,
\begin{equation}\label{eq:layer-prefix}
 \frac1n\sum_\sigma\dim(V_i\cap H_\sigma)
 \le\dim V_{i+1}+a_i\left(R-\frac{ip}{n}+\frac{\varepsilon}{8}\right).
\end{equation}

\smallskip\noindent\textit{Choice of weights.}
Each message in $\mathcal C$ matches at least a fraction $R+\varepsilon$ of the prefixes. We choose a weighted sum of dimensions for which the average in \eqref{eq:layer-prefix} is at most a fraction $\tau=R+\varepsilon/2$ of the original sum. To account for the term $\dim V_{i+1}$, put $W_{-1}=0$ and $w_0=W_0=1$. For $1\le i<m$ put
\[
 w_i=\frac{1-\tau}{3\varepsilon/8+ip/n}\,W_{i-1},\qquad
 W_i=W_{i-1}+w_i.
\]
Define
\[
 \Phi(V)=\sum_{i=0}^{m-1}w_i\dim V_i=\sum_{i=0}^{m-1}W_i a_i.
\]
The first expression shows that $\Phi$ is monotone under inclusion and that $\Phi(V)\ge1$ for $V\ne\{0\}$. Since $\sum_i w_i\dim V_{i+1}=\sum_i W_{i-1}a_i$, summing \eqref{eq:layer-prefix} with these weights gives
\begin{equation}\label{eq:weighted-prefix}
 \begin{gathered}
 \frac1n\sum_\sigma\Phi(V\cap H_\sigma)\narrowbreak
 \le\sum_{i=0}^{m-1}a_i
 \left[W_{i-1}+w_i\left(R-\frac{ip}{n}+\frac{\varepsilon}{8}\right)\right]
 \le\tau\Phi(V).
 \end{gathered}
\end{equation}
The expression in brackets equals $\tau W_i$ for $i\ge1$ and is at most $\tau W_0$ for $i=0$.

\smallskip\noindent\textit{From dimensions to list size.}
Suppose $|\mathcal C|\ge2$. Define
\[
 D=\max_{\substack{\mathcal A\subseteq\mathcal C\\|\mathcal A|\ge2}}
 \frac{|\mathcal A|-1}{\Phi(V(\mathcal A))}.
\]
Choose a maximizing subset $\mathcal P$ and put $M=|\mathcal P|$. Thus $D\Phi(V(\mathcal P))=M-1$. We will use the maximum both for subsets of $\mathcal P$ and for $\mathcal C$ itself.
Let $\mathcal P_\sigma$ consist of the $c_\sigma$ members of $\mathcal P$ matching prefix $\sigma$. If $c_\sigma\ge2$, then $V(\mathcal P_\sigma)\subseteq V(\mathcal P)\cap H_\sigma$. By the choice of $\mathcal P$ and monotonicity of $\Phi$,
\[
 c_\sigma\le1+D\Phi(V(\mathcal P_\sigma))\le1+D\Phi(V(\mathcal P)\cap H_\sigma).
\]
The inequality is automatic for $c_\sigma\le1$. Summing over the $n$ prefixes and applying \eqref{eq:weighted-prefix} yields
\[
 (R+\varepsilon)M\le\frac1n\sum_\sigma c_\sigma
 \le1+\tau(M-1).
\]
Rearranging gives $(\varepsilon/2)(M-1)\le 1-R-\varepsilon$. Since $\Phi(V(\mathcal P))\ge1$, we have $D\le M-1\le2(1-R-\varepsilon)/\varepsilon$. Now $|\mathcal C|-1\le D\Phi(V(\mathcal C))$. Using \eqref{eq:layer-rank} in the second expression for $\Phi$ gives
\begin{equation}\label{eq:weighted-list}
 |\mathcal C|\le 1+\frac{2(1-R-\varepsilon)}{\varepsilon}
       (\ell-1)\sum_{i=0}^{m-1} W_i .
\end{equation}
This also holds for lists of size at most one. For $1\le i<m$ we have $ip<t$, so
\[
 \frac{W_i}{W_{i-1}}
 =\frac{1-R-\varepsilon/8+ip/n}{3\varepsilon/8+ip/n}
 \le\frac{8}{3\varepsilon}.
\]
Since $m\le\kappa$ and $\ell-1<4/\varepsilon$, \eqref{eq:weighted-list} is $O_\kappa(\varepsilon^{-(\kappa+1)})$. If $R\ge R_0>0$, then $p/n\ge R_0/\kappa$, so all ratios are bounded in terms of $\kappa$ and $R_0$. This gives $O_{\kappa,R_0}(\varepsilon^{-2})$.
\end{proof}

Still assuming $s\ge S$, suppose that $t=(\kappa-1)p+b$ with $1\le b\le p$. Then the last space $V_{\kappa-1}$ consists of polynomials of degree less than $b$. Replacing the last estimate $a_{\kappa-1}\le\ell-1$ by $a_{\kappa-1}\le b$ gives
\begin{equation}\label{eq:short-layer}
 |\mathcal C|\le 1+\frac{2(1-R-\varepsilon)}{\varepsilon}
 \left((\ell-1)\sum_{i=0}^{\kappa-2}W_i+bW_{\kappa-1}\right).
\end{equation}
Since $W_i\le(8/(3\varepsilon))^i$, both terms in parentheses are $O_{\kappa,b}(\varepsilon^{-(\kappa-1)})$ for fixed $b$. Thus \eqref{eq:short-layer} gives $|\mathcal C|=O_{\kappa,b}(\varepsilon^{-\kappa})$. These estimates concern the output list. Algorithm~\ref{alg:prune} still tests the same sets of positions.

\subsection{Limits of the list bound}\label{subsec:ratio-example}

The sharper bound $\ell$ in Corollary~\ref{cor:large-s-bit} uses $p\ge t$. The following example shows that even when $s\ge S$ the same bound can fail under the hypotheses of Theorem~\ref{thm:bounded-ratio}.

\begin{example}\label{ex:trace}
Take $q=r=16$ and evaluate at all elements of $\F_{16}$. Set $s=512$, $n=8192$, $t=5s=2560$, $\kappa=1280$ and $\varepsilon=3/16$.
Then $t=\kappa p$, $\ell=22$, $S=470$ and $e=4096$. Let the received column at $\alpha$ be $(\alpha,0,\ldots,0)^{\mathsf T}$. For $a\in\F_{16}^*$ and $b\in\F_2$ put
\[
 g_{a,b}(X)=aX^s+a^3X^{2s}+a^7X^{4s}+b/a .
\]
These $30$ polynomials are distinct by their coefficients of $X^s$ and $1$, and have degree $4s<t$. Since $s$ is a power of two, their Hasse derivatives of orders $1,\ldots,s-1$ vanish. Also $\alpha^{512}=\alpha^2$ on $\F_{16}$, so
\[
 g_{a,b}(\alpha)-\alpha
 =a^{-1}\bigl(\operatorname{Tr}_{\F_{16}/\F_2}(a\alpha)+b\bigr).
\]
The trace $x+x^2+x^4+x^8$ defines a nonzero $\F_2$-linear functional, since this nonzero polynomial has degree less than $16$. Each message agrees on eight whole columns and fails at the first entry of the other eight. Thus all $30$ messages have distance $8s=e$, whereas $\ell=22$.
\end{example}

One can also ask whether a polynomial list bound could hold without any restriction on the characteristic. We transfer the Reed--Solomon lower bound of Alrabiah, Goyal and Guruswami~\cite[Theorem~1.1]{agg} to each fixed multiplicity.

\begin{proposition}\label{prop:unbounded}
For every fixed $s\ge1$ there are infinitely many HRS codes of characteristic two and rate in $(1/8,1/4]$ with an NRT ball of radius $\lfloor n-t-n/10\rfloor$ containing $n^{\Omega(\log n)}$ codewords.
\end{proposition}
\begin{proof}
Take $r=2^{4m}$ and evaluate at all points of $\F_r$. Applying \cite[Theorem~1.1]{agg} with base field $\F_2$ and rate $1/4$ gives a received word $(y_\alpha)_{\alpha\in\F_r}$ with $r^{\Omega(\log r)}$ distinct polynomials $f$ of degree less than $r/4$ agreeing with it on at least a $1/2-O(r^{-1/4})$ fraction of the points.

Let $b$ be the largest power of two at most $s$. Set $t=br/4$ and take $(y_\alpha^b,0,\ldots,0)^{\mathsf T}$ as the received column at $\alpha$. The map $f\mapsto g=f^b$ is injective and $\deg g<t$. Since $g(\alpha+T)=f(\alpha+T)^b$ has only powers of $T$ divisible by $b$, each original match gives at least $b$ correct entries in that column. For all sufficiently large $m$,
\[
 \frac{\agr(g,\recv)}{n}-\frac tn
 \ge\frac bs\left(\frac14-O(r^{-1/4})\right)>\frac1{10},
\]
as $1/2<b/s\le1$. This also gives the stated rate interval since $t/n=b/(4s)$. Finally, $n=rs$ with $s$ fixed, so the list has size $n^{\Omega(\log n)}$.
\end{proof}

Here $t/p=br/8$ tends to infinity. The construction rules out an unrestricted guarantee over all finite fields.

\subsection{Dependence on the number of evaluation points}\label{subsec:ratio-columns}

Example~\ref{ex:trace} rules out the particular bound $\ell$ for some values of $\kappa$. The next family rules out every bound linear in $1/\varepsilon$ with a constant depending only on $\kappa$. It also shows that the exponent in \eqref{eq:short-layer} is sharp for fixed $b$ and $\kappa\ge2$.

\begin{remark}\label{rem:ratio-lower}
Fix integers $\kappa\ge2$ and $b\ge1$. For sufficiently small $\varepsilon>0$, put $r=\lfloor1/(2\varepsilon)\rfloor\ge\kappa$ and choose a prime $p\ge\max\{S,r,2b\}$. Take $q=s=p$, $t=(\kappa-1)p+b$ and any $r$ distinct points of $\F_p$. At $\alpha$ let the received column be $(\alpha^\kappa,0,\ldots,0)^{\mathsf T}$. For each $\kappa$-subset $A$ of the evaluation points put
\[
 f_A(X)=X^{\kappa p}-\prod_{a\in A}(X^p-a).
\]
The leading terms cancel, so $\deg f_A\le(\kappa-1)p<t$. Since $(\alpha+T)^p=\alpha+T^p$, the Hasse derivatives of orders $1,\ldots,p-1$ vanish and the first entry agrees precisely on $A$. Thus
\[
 \agr(f_A,\recv)=\kappa p\ge t+\varepsilon rp,
\]
where we used $b\le p/2$ and $\varepsilon r\le1/2$. In particular $t+\varepsilon n\le n$.

Conversely, for every message $f$ in the ball, $f-\alpha_j^\kappa$ vanishes to order at least $\mu_j(f,\recv)$ at $\alpha_j$. If $f'$ were nonzero, its zeros would have total multiplicity at least $\agr(f,\recv)-r\ge t$, since $\varepsilon s\ge1$. Hence $f'=0$ and $f(X)=g(X^p)$ with $\deg g<\kappa$. Each column contributes either $p$ or zero. Agreement greater than $(\kappa-1)p$ forces the monic polynomial $Z^\kappa-g(Z)$ to have at least $\kappa$ distinct roots among the evaluation points. These roots determine $A$ and give $f=f_A$. Consequently
\[
 |\mathcal C|=\binom r\kappa=\Theta_\kappa(\varepsilon^{-\kappa}).
\]
Already $\kappa=2$ and $b=1$ give $t=p+1$ and a quadratic list size in $1/\varepsilon$. Thus $t\le\kappa p$ and $s\ge S$ alone cannot guarantee $O(\kappa/\varepsilon)$ messages. The rate in this construction is $R=(\kappa-1+b/p)/r$, which tends to zero with $\varepsilon$. The example leaves open the possibility of a linear bound in $1/\varepsilon$ when $R$ is bounded away from zero.
\end{remark}

In Remark~\ref{rem:ratio-lower}, increasing $p$ makes the multiplicity arbitrarily large while $r$ stays fixed for each $\varepsilon$. We now show that sufficiently many evaluation points restore the bound $\ell$. We also obtain this bound when $p$ is large relative to $s$. Write $x_+=\max\{x,0\}$.

\begin{proposition}\label{prop:ratio-average}
Suppose $t\le\kappa p$. For $s\ge1$ and $L\ge1$, put
\[
 A=t-1+\frac{(r-1)(L-1)}2+(\kappa-1)(Ls-p)_+ .
\]
For any $L+1$ distinct messages $f_0,\ldots,f_L$ and any received matrix $\recv$,
\begin{equation}\label{eq:ratio-average}
 \frac1{L+1}\sum_{a=0}^{L}\dn(\recv,\EV(f_a))
 \ge\frac{L}{L+1}(n-A).
\end{equation}
Under the hypotheses of Theorem~\ref{thm:bounded-ratio}, the list has size at most $\ell$ if $s\ge S$ and
\[
 p\ge s\ell\qquad\text{or}\qquad r\ge\frac{2(\kappa-1)\ell}{\varepsilon}.
\]
\end{proposition}
\begin{proof}
We use the grouping argument of Theorem~\ref{thm:average} over $K_0=\F_q(X^p)$. This choice ensures a nonzero Wronskian, but the change of basis may introduce zeros at evaluation points. Each unit of degree in a numerator in $X^p$ uses $p$ degrees of the Wronskian and can cost at most $Ls$ repeated matches. The difference accounts for the term $(Ls-p)_+$.

For $i\ge0$ and $P,Q\in\F_q[X]$ with $Q\ne0$, define the Hasse derivative of a rational function by
\[
 \hder{i}(P/Q)=[T^i]\frac{P(X+T)}{Q(X+T)}.
\]
We expand the quotient in $\F_q(X)[[T]]$. This is possible since its denominator has nonzero constant term $Q(X)$ in $\F_q(X)$. For $0\le i<p$, the operator $\hder{i}$ is $K_0$-linear because the expansion of every element of $K_0$ involves only powers of $T^p$.

The monomials $1,X,\ldots,X^{p-1}$ form a basis of $\F_q(X)$ over $K_0$. They span since $X^p\in K_0$, and clearing denominators shows independence by comparing exponents modulo $p$. Let $v_1,\ldots,v_d$ be $K_0$-independent polynomials of degree less than $t$, so $d\le p$. Their Hasse Wronskian $W(v_1,\ldots,v_d)$ as in Lemma~\ref{lem:prefix-dim} is nonzero. Even for $d=p$, all derivative orders used are less than $p$. Indeed, if two degrees are congruent modulo $p$, cancel the higher leading term by subtracting a scalar multiple of $X^{ap}$ times the other polynomial for a suitable $a\ge0$. This preserves the determinant and decreases the sum of degrees. Independence prevents a zero column. Once all degrees are distinct modulo $p$, the Vandermonde calculation in Lemma~\ref{lem:prefix-dim} applies.

For a set $\mathcal P$ of $M\le L+1$ messages, let $E(\mathcal P)=\sum_{j,k}(c_{j,k}-1)_+$ count repeated matches as in the proof of Theorem~\ref{thm:average}. We prove by induction on $M\ge1$ that $E(\mathcal P)\le(M-1)A$ with $A$ as in the statement.

The claim holds for $M=1$. Otherwise take a $K_0$-affine basis $g_0,\ldots,g_d$ from $\mathcal P$ and form the groups $\mathcal P_i$ by successive affine spans as in Theorem~\ref{thm:average}, now over $K_0$. Put $v_i=g_i-g_0$ for $1\le i\le d$. For $f\in\mathcal P_i$ with $i>0$ write
\[
 f-g_0=\sum_{a=1}^{i}c_{a,f}(X^p)v_a,\quad
 c_{i,f}(Z)=P_{i,f}(Z)/D_i(Z)\ne0 .
\]
Choose a common denominator $D_i$ in each group and cancel common factors of the denominator and all numerators. Since $c_{i,g_i}=1$, the numerators in that group have gcd one. Let $b_i=\max_{f\in\mathcal P_i}\deg P_{i,f}$.

Choose one representative $u_i$ from each group, with $u_0=g_0$. The change of basis from $v_i$ to $u_i-g_0$ is triangular. By $K_0$-linearity,
\begin{align*}
 W(u_1-g_0,\ldots,u_d-g_0)
 &=W_*(X)\prod_{i=1}^d P_{i,u_i}(X^p),\\
 W_*(X)&=\frac{W(v_1,\ldots,v_d)}{\prod_{i=1}^dD_i(X^p)} .
\end{align*}
For any irreducible factor in $\F_q[X]$, we can choose a numerator in each group that avoids this factor after substituting $Z=X^p$, by the groupwise gcd condition. Thus the products have gcd one. Hence $W_*$ is a nonzero polynomial. Choosing all numerators of maximal degree gives
\begin{equation}\label{eq:ratio-budget}
 \deg W_*+p\sum_i b_i\le d(t-1)-\binom d2 .
\end{equation}
We also have $\sum_i b_i\le d(\kappa-1)$. To see this, represent each $v(X)=\sum_{a=0}^{p-1}X^a\gamma_a(X^p)$ by its column of coefficients $\gamma_a(Z)$, each of degree at most $\kappa-1$. The columns representing $v_1,\ldots,v_d$ are independent over $\F_q(Z)$, so they have a nonzero $d$-row minor. For the columns representing $u_i-g_0$, the same minor is multiplied by $\prod_{i=1}^d\bigl(P_{i,u_i}(Z)/D_i(Z)\bigr)$. The gcd argument shows that the original minor divided by $\prod_iD_i(Z)$ is a nonzero polynomial. Maximizing the numerator degrees now gives the claim since the new minor has degree at most $d(\kappa-1)$.

Fix a column $j$. In each group choose $u_i$ with the longest correct prefix and put $\mu_i=\mu_j(u_i,\recv)$. The number of repeated matches across groups in this column is
\[
 \sum_{k=1}^s\bigl(\#\{i:\mu_i\ge k\}-1\bigr)_+
 =\sum_{i=0}^d\mu_i-\max_i\mu_i .
\]
For each $i>0$ with $P_{i,u_i}(\alpha_j^p)=0$, replace $u_i$ by a member of its group whose numerator is nonzero there. Such a member exists by the gcd property. Let $N_j$ be the number of replacements in column $j$ and let $\widetilde\mu_i$ be the prefix lengths after replacement. Each replacement decreases the sum of the prefix lengths by at most $s$ and cannot increase their maximum. Over all columns, group $i$ requires at most $|\mathcal P_i|b_i\le Lb_i$ replacements, since the $\alpha_j^p$ are distinct and the other $d$ groups are nonempty.

After replacement the order of the Wronskian at $\alpha_j$ equals $\operatorname{ord}_{\alpha_j}W_*$. Taking the representative with the longest remaining match as the base point for differences changes the determinant only by a sign. Each difference vanishes to at least the prefix length of the other representative. Applying the argument of Lemma~\ref{lem:prefix-dim} to these differences gives
\[
\begin{aligned}
 \sum_i\mu_i-\max_i\mu_i
 &\le \sum_i\widetilde\mu_i-\max_i\widetilde\mu_i+sN_j\\
 &\le \operatorname{ord}_{\alpha_j}W_*+\binom d2+sN_j .
\end{aligned}
\]
Summing over $j$ and using $\sum_j N_j\le L\sum_i b_i$, we get
\begin{align*}
 &E(\mathcal P)-\sum_{i=0}^d E(\mathcal P_i)\\
 &\quad\le\deg W_*+r\binom d2+sL\sum_i b_i\\
 &\quad\le d(t-1)+(r-1)\binom d2+(sL-p)\sum_i b_i\\
 &\quad\le dA,
\end{align*}
by \eqref{eq:ratio-budget}, $d\le L$ and $\sum_i b_i\le d(\kappa-1)$. The induction hypothesis gives $E(\mathcal P)\le(M-1-d)A+dA=(M-1)A$. For $M=L+1$ the total agreement is at most $n+LA$, proving \eqref{eq:ratio-average}.

Take $L=\ell$. Under either stated condition, the difference between $1-R$ and the right side of \eqref{eq:ratio-average} divided by $n$ is at most
\[
 \frac{1}{\ell+1}+\frac{\ell-1}{2s}
 +\frac{(\kappa-1)(\ell s-p)_+}{n}
 <\frac{\varepsilon}{4}+\frac{\varepsilon}{8}+\frac{\varepsilon}{2}<\varepsilon .
\]
This excludes $\ell+1$ messages in the ball.
\end{proof}

\section{Conclusion}\label{sec:concl}
For bounded $t/p$ and fixed $\varepsilon$, deterministic list decoding up to relative radius $1-R-\varepsilon$ is possible in polynomial time for every multiplicity. For fixed $s$, the joint count gives an interpolation order with $\log d=O_s(1/\varepsilon)$. The exponent of $n$ in the resulting time bound is $\kappa\exp(O_s(1/\varepsilon))$. Can this exponent be reduced to $O(\kappa/\varepsilon)$, as in the linear decoder for $s\ge S$?

For $s\ge S$, the list size is $O_\kappa(\varepsilon^{-(\kappa+1)})$ at all rates. When $t=(\kappa-1)p+b$ with $b$ fixed and $\kappa\ge2$, \eqref{eq:short-layer} and Remark~\ref{rem:ratio-lower} give the sharp exponent $\kappa$. Does the bound $O_\kappa(\varepsilon^{-\kappa})$ hold for all $t\le\kappa p$ in this range of multiplicities? The examples in Remark~\ref{rem:ratio-lower} have rates tending to zero. For $s\ge S$ and $R\ge R_0>0$, can the quadratic bound $O_{\kappa,R_0}(\varepsilon^{-2})$ be improved to $O_{\kappa,R_0}(1/\varepsilon)$?

\section*{Acknowledgment}
The authors used OpenAI's ChatGPT to assist with drafting and revising the manuscript, with checking the proofs and with counting the variables and constraints in the interpolation systems of Sections~\ref{sec:interpolation} and~\ref{sec:variable} and calculating the list size bounds in Sections~\ref{sec:decoding}, \ref{sec:variable} and~\ref{sec:bounded-ratio}.

\ifCLASSOPTIONtwocolumn
  \IEEEtriggeratref{14}
\fi

\end{document}